\documentclass[aps, 10pt, prd, longbibliography,
               notitlepage, twocolumn, superscriptaddress,
               nofootinbib, floatfix]{revtex4-2}

\usepackage{amsmath}
\usepackage{siunitx}
\usepackage{amssymb}
\usepackage{amsfonts}
\usepackage[utf8]{inputenc}
\usepackage[T1]{fontenc}
\usepackage{comment}
\usepackage{mathrsfs}
\usepackage{lmodern}
\usepackage[protrusion=true, expansion=true, tracking=true, spacing=true,
stretch=10, shrink=10]{microtype}
\usepackage[linktocpage,breaklinks,unicode=true,psdextra]{hyperref}
\usepackage[dvipsnames]{xcolor}

\usepackage{enumitem}
\usepackage{graphicx}

\hypersetup{colorlinks=true,
            citecolor=NavyBlue,
            linkcolor=NavyBlue,
            urlcolor=NavyBlue}

\newcommand{\dd}{\textrm{d}}

\newcommand{\ee}{\textrm{e}}

\newcommand{\sw}{{}_{s}}

\newcommand{\horp}{\mathscr{H}^{+}}
\newcommand{\scrip}{\mathscr{I}^{+}}

\newcommand{\rstar}{r_{*}}

\newcommand{\pt}{\partial_{\tau}}

\newcommand{\RN}{Reissner--Nordstr\"om}
\newcommand{\CT}{Couch--Torrence}
\newcommand{\NP}{Newman--Penrose}

\newcommand{\uiuc}{\affiliation{Department of Physics and
Illinois Center for Advanced Studies of the Universe,\\
The Grainger College of Engineering,
University of Illinois Urbana-Champaign, Urbana, Illinois 61801, USA}}

\newcommand{\umd}{\affiliation{Institute for Physical Science and Technology,
University of Maryland, College Park, 20742, Maryland, USA}}

\begin{document}
\title{Manifest horizon-infinity duality in the extremal Reissner--Nordström spacetime}

\begin{abstract}
    A remarkable duality known as Couch--Torrence symmetry exists between
    extremal black hole horizons and null infinity that links horizon dynamics
    to the asymptotic structure of gravitational fields. To make this
    horizon-infinity duality manifest at the numerical level, we construct a
    hyperboloidal formulation
    of the linearized spin-weighted perturbations of extremal \RN{} black holes.
    Both boundaries are included in a single compact domain, where the
    Couch--Torrence inversion becomes a spatial reflection combined with a
    reversal of the spin weight. The evolution system describes scalar,
    electromagnetic fields, and gravitational fields with constrained
    electromagnetic dynamics. We express, through a simple formula, the Aretakis
    and Newman--Penrose charges on common time slices and numerically verify
    their conservation and matching. Moreover, we confirm the duality for asymmetric
    initial data and resolve the corresponding late-time power-law tails at
    both boundaries. This provides the first time-domain numerical analysis of
    spin-weighted perturbations in the extremal Reissner--Nordström spacetime and a
    direct dynamical realization of the correspondence between horizon and
    asymptotic data.
\end{abstract}

\author{Sagnik Saha}               \email{sagniks2@illinois.edu} \uiuc
\author{Hector O. Silva}           \email{hosilva@illinois.edu}  \uiuc
\author{{An\i l} {Zengino\u{g}lu}} \email{anil@umd.edu}          \umd
\date{\today}

\maketitle

\section{Introduction} \label{sec:intro}

Asymptotically flat spacetimes have the remarkable property that spatial
inversions can be used to conformally map future null infinity $\scrip$ onto
the vicinity of a nonrotating, non-expanding extremal horizon~\cite{Agrawal:2025fsv}.
A special example is the extremal \RN{} spacetime, which is self-dual
under such an inversion, meaning that the mapping is a conformal isometry of
the spacetime onto itself, exchanging $\scrip$ with its own future event
horizon $\horp$~\cite{Couch1984}.
As a result of this inversion symmetry, which we hereafter refer to as the
\CT{} (CT) inversion, the horizon dynamics of massless fields are naturally
linked to their asymptotic structure at $\scrip$.

This duality was used to analytically obtain the late-time tails of linear scalar
\cite{Ori:2013iua,Sela:2015vua,Angelopoulos:2018uwb} and coupled
electromagnetic and gravitational~\cite{Sela:2016qau} perturbations of the
extremal \RN{} spacetime, the latter using Moncrief's gauge-invariant formalism
\cite{Moncrief:1974gw,Moncrief:1974ng,Moncrief:1975sb}.
An early numerical indication of this duality was found in
Ref.~\cite{Blaksley:2007ak} which observed equal tail decay rates at $\scrip$
and $\horp$ for linear massless scalar fields on the extremal \RN{} spacetime;
see also Ref.~\cite{Lucietti:2012xr}.
The CT symmetry has also proven useful in the study of nonlinear fields on the
extremal \RN{} background: Ref.~\cite{Bizon:2016flx} studied a Yang--Mills
field, while Ref.~\cite{Angelopoulos:2016hln} considered a class of semilinear
wave equations structurally motivated by the CT
inversion.
The CT duality was also extended to more general spacetimes, including
nonasymptotically flat~\cite{Charalambous:2025hlc} or higher
dimensional~\cite{Akhond:2026suo} ones.

The consequences of this duality go beyond the equivalence of the dynamics of
the fields themselves.
About sixty years ago, Newman and Penrose established the existence of
conserved quantities at $\scrip$ for massless fields of arbitrary spin, which
have since come to be known as the \NP{}
charges~\cite{Newman:1968uj,Newman:1965ik}.
Recent studies have established a connection between the \NP{} charges and
the asymptotic charges associated with Bondi--Metzner--Sachs
supertranslations~\cite{Godazgar:2018vmm,Godazgar:2018dvh,Godazgar:2018qpq,Macaulay:2022opn},
thereby suggesting that the \NP{} charges may admit an interpretation as
Noether charges.

On the other hand, Aretakis showed that massless scalar fields on extremal,
stationary, and axisymmetric black hole spacetimes admit a further set of
conserved quantities on $\horp$, whose existence gives rise to dynamical
instabilities under linear perturbations~\cite{Aretakis:2011ha,Aretakis:2011hc,Aretakis:2012ei}.
These results were extended to massive scalar fields, to linearized
electromagnetic and gravitational perturbations of extremal \RN{} and Kerr
black holes, and to extremal black holes in higher
dimensions~\cite{Lucietti:2012sf,Lucietti:2012xr,Murata:2012ct,Apetroaie:2022rew,Katagiri:2021xig}.
Numerical studies of such instabilities in the nonlinear regime on an extremal
\RN{} background were also done, for instance, in
Refs.~\cite{Murata:2013daa,Gelles:2025gxi}.
In analogy with the \NP{} charges, the conserved quantities in this context are
usually named Aretakis charges. However, it remains unclear whether
they correspond to underlying symmetries of a given spacetime.
Recent work suggests that the Aretakis charge can be inferred from measurements
at a finite distance from the horizon, thus constituting a form of ``hair'' for
extremal black holes~\cite{Angelopoulos:2018yvt,Burko:2020wzq}, an effect which
may even persist in a transient sense for near-extremal black
holes~\cite{Gonzalez-Quesada:2021mmz}.

For the extremal \RN{} spacetime in particular, one would expect a
correspondence between the \NP{} and Aretakis charges associated with the
(conformally rescaled) spin-weighted fields, owing to the exchange of $\scrip$
and $\horp$ under the CT inversion. This is indeed the case, as shown
analytically for
scalar~\cite{Bizon:2012we,Lucietti:2012xr,Bhattacharjee:2018pqb},
electromagnetic~\cite{Fernandes:2020jto}, and linearized
gravitational~\cite{Agrawal:2025fsv} perturbations.
Analogous relations, but usually less direct, were found in more
general extremal spacetimes, including rotating black
holes~\cite{Agrawal:2025fsv,Godazgar:2017igz,Cvetic:2018gss,Cvetic:2020zqb}.

In this paper, we consider massless spin-weighted linear perturbations of the
extremal \RN{} spacetime, with the goal of making the CT duality between
$\scrip$ and $\horp$ manifest at the numerical level.
To this end, we study the perturbations using a hyperboloidal foliation of the
compactified spacetime, in which the evolution is carried out on spacelike
hypersurfaces that intersect both $\horp$ and
$\scrip$~\cite{Zenginoglu:2007jw,Zenginoglu:2008wc,Zenginoglu:2009ey,PanossoMacedo:2018hab,PanossoMacedo:2023qzp,Zenginoglu:2025bridge}.
We construct a hyperboloidal slicing adapted to the CT
inversion, such that both boundaries are included in a single compact
domain, and the inversion amounts to a simple spatial reflection combined with
a spin-weight reversal of the (conformally rescaled) fields.
Using this construction, we carry out, to the best of our knowledge,
the first numerical analysis of gravitational perturbations in the extremal \RN{}
spacetime, hence providing a direct dynamical realization of the correspondence
between horizon and asymptotic data. This complements the analytic results of
Ref.~\cite{Agrawal:2025fsv}, which served as a major inspiration for our study.

This work is organized as follows.
In Sec.~\ref{sec:rn}, we review the extremal \RN{} spacetime and
construct a hyperboloidal slicing thereof adapted to the inherent CT symmetry.
In Sec.~\ref{sec:wave_equations}, we present the spin-weighted wave equations
we will study, and derive a hyperboloidal-coordinate matching of \NP{} and Aretakis
charges.
In Sec.~\ref{sec:num_methods}, we describe the numerical methods we employ for
our time-domain evolutions, and how we numerically compute the \NP{} and Aretakis
charges.
We present our numerical results in Sec.~\ref{sec:results}, and summarize our
findings in Sec.~\ref{sec:conclusions}.
The main text is supplemented by three Appendices. In Appendix~\ref{app:num_diag}
we present various numerical diagnostics we used to validate our code. In
Appendix~\ref{app:elim_td} we detail our algorithm for computing
the \NP{} and Aretakis charges. In Appendix~\ref{app:ar_np_lgs},
we present additional results for the charges.

We use geometrical units $c = G = 1$, and the mostly plus metric signature.

\section{The extremal \RN{} spacetime} \label{sec:rn}

We consider the exterior region of the extremal \RN{} black hole. We denote the
areal radius by $r$, and define the shifted radial coordinate as,
\begin{equation}\label{eq:shifted_r}
	x = r-M.
\end{equation}
The future event horizon, $\horp$, is located at \(x=0\), while future null
infinity, $\scrip$, is reached as \(x \rightarrow \infty\).  In terms of \(x\),
the line element is
\begin{equation}
    \dd s^2
    =
    - f^2     \, \dd t^2
    + f^{-2}  \, \dd x^2
    + (x+M)^2 \,\dd \omega^2,
    \label{eq:ern_metric_x}
\end{equation}
where
\begin{equation}
    f = x / (x + M),
    \label{eq:def_f}
\end{equation}
and \(\dd \omega^2\) is the unit round metric on the two-sphere.

The CT symmetry of the extremal \RN{} metric, as discussed in Sec.~\ref{sec:intro}, takes the form
\begin{equation}\label{eq:conform_sym_x}
	\iota: x \mapsto M^2/x \qquad \mathrm{or} \qquad r \mapsto Mr/(r-M).
\end{equation}
Defining the tortoise coordinate, $\rstar$, as,
\begin{equation}
    \dd \rstar/ \dd x = f^{-2}
    \implies
    \rstar
    =
    x - M^2/x + 2M \ln (x/M),
    \label{eq:tortoise_x}
\end{equation}
the inversion symmetry is equivalent to the reflection symmetry
$\iota:\rstar \mapsto -\rstar$,
which exchanges $\horp$ and $\scrip$.

\subsection{Hyperboloidal slicing} \label{sec:hyper_slice}

We now construct spacelike, horizon-penetrating, future hyperboloidal slices
that are invariant under the CT inversion.
We start by introducing a new time coordinate,
\begin{equation}\label{eq:tau_defn}
  \tau = t - h(\rstar),
\end{equation}
where $h(r_*)$ is known as the height function. By further defining the boost function as,
\begin{equation}\label{eq:boost_defn}
    H(r_*) = \dd h/\dd r_*,
\end{equation}
we find that \(\dd t = \dd \tau + H\,\dd r_*\), and the line element~\eqref{eq:ern_metric_x} becomes:
\begin{align}
    \begin{split}
        \dd s^2
        &=
        -f^2  \dd \tau^2
        -2H \,\dd \tau\,\dd x
        +
        f^{-2}(1-H^2) \,\dd x^2
        \\
        &\quad \, +
        (x+M)^2 \, \dd \omega^2 .
    \end{split}
    \label{eq:metric_tau_x_general}
\end{align}

Our requirements on the hyperboloidal slicing places three constraints on $H$:
\begin{enumerate}[leftmargin=*]
    \item First, because the hypersurfaces of constant-$\tau$ are required to
    be spacelike, we must have:
    \begin{equation}\label{eq:abs_h_cond}
      |H|<1.
    \end{equation}
    This constraint follows from evaluating Eq.~\eqref{eq:metric_tau_x_general}
    at constant $\tau$ (i.e., $\dd \tau = 0$), and imposing $\dd s^2 > 0$.
    \item Second, because the constant-$\tau$ hypersurfaces are required to approach
    $\horp$ and $\scrip$, they are asymptotically null. That is, we require
    that,
    \begin{subequations} \label{eq:tau_asympt_null}
        \begin{align}
            \tau \rightarrow v, \quad & \textrm{as} \quad x \rightarrow 0, \\
            \tau \rightarrow u, \quad & \textrm{as} \quad x \rightarrow \infty,
        \end{align}
    \end{subequations}
    where $u$ and $v$ are the null coordinates,
    \begin{equation}\label{eq:null_coords}
        u = t-r_*, \quad \textrm{and} \quad v = t+r_*.
    \end{equation}
    Combining Eqs.~\eqref{eq:tau_defn},~\eqref{eq:tau_asympt_null},
    and~\eqref{eq:null_coords}, we find the additional requirements on $H$:
    \begin{subequations}\label{eq:H_asympt_null_req}
      \begin{align}
        H \rightarrow -1, \quad & \textrm{as} \quad x \rightarrow 0, \\
        H \rightarrow +1, \quad & \textrm{as} \quad x \rightarrow \infty.
      \end{align}
    \end{subequations}
    \item Finally, because the CT inversion acts as \(\rstar \mapsto -
        \rstar\), the height and boost functions, $h$ and $H$, must be even and odd functions of $\rstar$, respectively.
        That is, using Eqs.~\eqref{eq:tau_defn} and
        \eqref{eq:boost_defn}, we have:
    \begin{equation}\label{eq:Hh_parity}
      h(r_*) = h(-r_*) \implies H(r_*) = -H(-r_*).
    \end{equation}
    This parity requirement on $H$ is compatible with the desired
    asymptotic behaviors~\eqref{eq:H_asympt_null_req}.
\end{enumerate}

A simple choice of the boost function $H$ that meets the
requirements~\eqref{eq:abs_h_cond},~\eqref{eq:H_asympt_null_req},
and~\eqref{eq:Hh_parity} is:
\begin{equation}
    H(x)
    =
    \frac{x^2-M^2}{x^2+M^2}.
    \label{eq:H_choice_x}
\end{equation}
Equation~\eqref{eq:H_choice_x} also satisfies the CT symmetry,
\begin{equation}
    H(M^2/x)
    =
    -H(x).
    \label{eq:H_CT_odd_x}
\end{equation}
We can integrate Eq.~\eqref{eq:H_choice_x} to obtain the CT-symmetric height function $h$.
Starting from the definition~\eqref{eq:boost_defn}, written in the form,
\begin{equation}
    H(x) = \frac{\dd h}{\dd x} \frac{\dd x}{\dd \rstar},
\end{equation}
we obtain,
\begin{equation}
    h(x)
    = x+\frac{M^2}{x} + 2M\ln\left(\frac{x^2+M^2}{Mx}\right) = h(M^2/x).
    \label{eq:h_choice_x}
\end{equation}

For our choice of the boost function \eqref{eq:H_choice_x}, the line
element~\eqref{eq:metric_tau_x_general} becomes:
\begin{align}
    \begin{split}
        \dd s^2
        &=
        -\left(\frac{x}{x+M}\right)^2 \dd \tau^2
        -2 \, \frac{x^2-M^2}{x^2+M^2}\,   \dd \tau\,\dd x
        \\
        &\quad\,
        + (2M)^2\frac{(x+M)^2}{(x^2+M^2)^2}\,\dd x^2
        +
        (x+M)^2 \, \dd \omega^2 .
    \end{split}
    \label{eq:metric_tau_x_explicit}
\end{align}
We stress that because $H$ obeys the
conditions~\eqref{eq:abs_h_cond},~\eqref{eq:H_asympt_null_req},
and~\eqref{eq:Hh_parity}, the time coordinate $\tau$ is horizon-penetrating
hyperboloidal, with \(\tau\to u\) at \(\scrip\), and \(\tau\to v\) at
\(\horp\).

\subsection{Conformal compactification}

We now introduce the dimensionless compactifying coordinate $\rho\in[-1,1]\to
(\horp, \scrip)$, defined as:
\begin{equation}\label{eq:rho_defn}
    \rho = (x-M)/(x+M).
\end{equation}
It follows that,
\begin{equation} \label{eq:x_R_fun_rho}
    \frac{x}{M} = \frac{1+\rho}{1-\rho},
    \qquad
    \frac{r}{M} = \frac{2}{1-\rho},
\end{equation}
and the CT inversion becomes the reflection \(\rho \mapsto -\rho\).

\begin{figure}[t]
    \includegraphics[width=0.85\columnwidth]{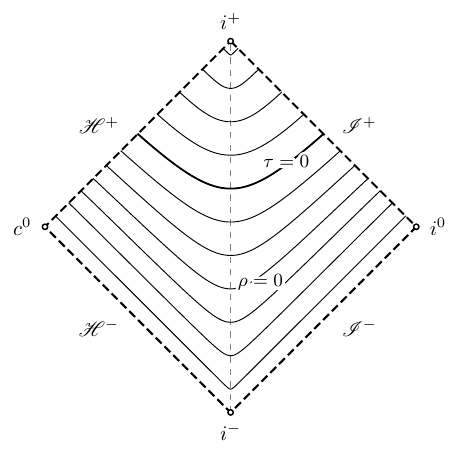}
    \caption{The conformal diagram of the extremal \RN{} exterior. Solid curves
    are constant-$\tau$ slices~\eqref{eq:h_choice_x}, with $\tau=0$
    emphasized. Dashed edges represent the horizons $\mathscr H^\pm$
    and null infinities $\mathscr I^\pm$. The CT inversion acts as a reflection about
    the vertical line $\rho=0$ ($r=2M$), exchanging the cylindrical end
    $c^0$ with spatial infinity $i^0$.}
    \label{fig:ern_conformal}
\end{figure}

In terms of $\rho$, the physical metric becomes
\begin{align}
    \begin{split}
        \dd s^2
        &=
        -\frac{(1+\rho)^2}{4}\,\dd \tau^2
        -\frac{8M\rho}{(1+\rho^2)(1-\rho)^2}\,\dd \tau\,\dd \rho
        \\
        &\quad\, +
        \frac{16M^2}{(1+\rho^2)^2(1-\rho)^2}\,\dd \rho^2
        +
        \frac{4M^2}{(1-\rho)^2}\,\dd \omega^2 .
    \end{split}
    \label{eq:physical_metric_tau_rho}
\end{align}
Using the standard conformal factor \(\Omega = 1/r = (1-\rho)/(2M)\),
the  conformally rescaled metric, defined as,
\begin{equation} \label{eq:conformal_metric_def}
    \dd \tilde{s}^2=\Omega^2(\rho) \, \dd s^2,
\end{equation}
is given as follows:
\begin{align}
    \begin{split}
        \dd \tilde{s}^2
        &=
        -\frac{(1-\rho^2)^2}{16M^2}\,\dd \tau^2
        -\frac{2\rho}{M(1+\rho^2)}\,\dd \tau\,\dd \rho
        \\
        &\quad\, +
        \frac{4}{(1+\rho^2)^2}\,\dd \rho^2
        +
        \dd \omega^2 .
    \end{split}
    \label{eq:conformal_metric_tau_rho}
\end{align}
The conformal metric~\eqref{eq:conformal_metric_tau_rho} is regular at both
endpoints \(\rho=\pm1\) and manifestly invariant under the CT inversion.
Moreover, the endpoints $\rho = \pm 1$ represent null hypersurfaces of the
conformal geometry. This is seen by formally defining the hypersurfaces
at the endpoints and their normal vectors as
\begin{equation}
    \Phi(x^\alpha) = \rho \pm 1,
    \quad
    \textrm{and}
    \quad
    n_{\alpha} = \Phi_{,\alpha} = \delta_\alpha{}^{\rho}.
\end{equation}
The requirement for the hypersurfaces to be null is that $n_{\alpha}n^{\alpha}
= 0$, which implies $\tilde{g}^{\rho \rho}|_{\rho = \pm 1} = 0$. From Eq.~\eqref{eq:conformal_metric_tau_rho}, \(\tilde g^{\rho\rho} = (1-\rho^2)^2/4\), which is zero at $\rho = \pm 1$ as required.

Figure~\ref{fig:ern_conformal} shows the conformal diagram of the extremal
\RN{} exterior, together with the hyperboloidal slices~\eqref{eq:h_choice_x}.

\subsection{Characteristic speeds}

The radial null curves of the metric \eqref{eq:conformal_metric_tau_rho} satisfy
\begin{equation}
    \tilde g_{\rho\rho}
    \left(\frac{\dd \rho}{\dd \tau}\right)^2
    +
    2\tilde g_{\tau\rho}
    \left(\frac{\dd \rho}{\dd \tau}\right)
    +
    \tilde g_{\tau\tau}
    =
    0.
\end{equation}
The coordinate speeds are then given by:
\begin{equation}
    c_\pm = \frac{\dd \rho}{\dd \tau}
    =
    \frac{
        -\tilde g_{\tau\rho}
        \pm
        (\tilde g_{\tau\rho}^2
            -
            \tilde g_{\tau\tau} \, \tilde g_{\rho\rho})^{1/2}
    }{
        \tilde g_{\rho\rho}
    },
    \label{eq:char_speed_general}
\end{equation}
or,
\begin{equation}
    c_{\pm}(\rho) = \pm \, (1\pm\rho)^2 (1+\rho^2) / (8M).
    \label{eq:cplus_cminus}
\end{equation}
Here, $c_-$ and $c_+$ are the ingoing and outgoing characteristic speeds,
mapped into each other by the CT inversion,
\begin{equation}
    c_+(-\rho)=-c_-(\rho).
\end{equation}

\begin{figure}[t]
    \includegraphics[]{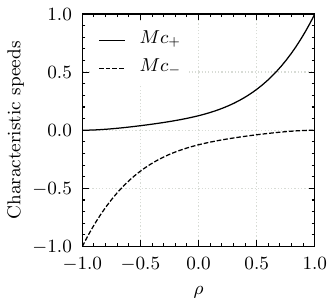}
    \caption{The speed of outgoing $c_+$ and ingoing $c_-$ characteristics
    as functions of $\rho$. The outgoing (ingoing) speed vanishes at
    $\rho = -1$ ($\rho = +1$), naturally imposing the physical boundary
    condition of no incoming characteristics into the domain.}
    \label{fig:char_speeds}
\end{figure}

Figure~\ref{fig:char_speeds} shows $c_{\pm}$ in the compactified domain. The
speeds are symmetric across the origin as expected from the CT symmetry.
The outgoing (ingoing) characteristic speed $c_{+}$ ($c_{-}$) also
vanishes at $\rho = -1$ ($\rho = +1$).
Hence, no physical incoming characteristic can enter the compactified domain
from either boundary.
Both $c_{\pm}$ are monotone increasing and bounded as follows:
$0 \leqslant c_+ \leqslant 1/M$ and $-1/M \leqslant c_- \leqslant 0$; at $\rho
= 0$, $c_{\pm} = \pm 1 / (8M)$.

\section{\CT{} symmetry for spin-weighted linear perturbations} \label{sec:wave_equations}

Having set-up the foliation of our spacetime and its subsequent
compactification, we now turn to the wave equations that will be the focus herein.

\subsection{Spin-weighted wave equations}

We adopt the curvature formulation of black hole perturbation theory:
spin-weighted \NP{} fields~\cite{Newman:1961qr} satisfying
Bardeen--Press--Teukolsky-type
equations~\cite{Bardeen:1973xb,Teukolsky:1972my,Teukolsky:1973ha}.
Our starting point is the unified equation of motion given by Eq.~(64) in
Agrawal~et~al.~\cite{Agrawal:2025fsv}, reproduced in Eq.~\eqref{eq:wave_eq} herein.
Written in terms of a single dynamical variable $\psi_s$, it governs minimally
coupled real massless scalar fields on, as well as electromagnetic and
gravitational perturbations of, Petrov type-D spacetimes.
The variable $\psi_s$ coincides, up to a multiplicative factor, with the scalar
field $\Phi$ for $s = 0$, the Maxwell scalars $\{\phi_0,\phi_2\}$ for $s = \pm
1$, and the Weyl scalars $\{\Psi_{0}, \Psi_4\}$ for $s =\pm 2$, respectively;
see Ref.~\cite{Agrawal:2025fsv}, Eq.~(65).

The aforesaid multiplicative factor is given as $W^{|s| - s}$, where $W$ is a
spin-weight zero scalar function which satisfies a set of constraints specified
in Eq.~(66) of Ref.~\cite{Agrawal:2025fsv}. Although the overall
multiplicative normalization of $W$ is conventional, the $W^4$ weighting for $s
= -2$ is essential, since it absorbs the relative decay rate of $\Psi_4$, and
thus provides the appropriate conformal weight for which the CT symmetry is
manifest.

Before proceeding, we mention an important caveat regarding the wave equation
under consideration. Since the (extremal) \RN{} spacetime has a nonzero
electromagnetic field, gravitational and electromagnetic perturbations are
coupled.
To study the gravitoelectromagnetic perturbation problem, one must consider the
coupled \NP{}/Teukolsky system; see e.g.,
Refs.~\cite{Chitre:1976bb,Giorgi:2018ldn,Giorgi:2020ujd,Moreno:2021neu,Hintz:2026jiw}.
However, since our main objective is to study the CT symmetric nature of the
spacetime, it is enough to consider a simplified version of the problem, which
is precisely what the wave equation of Ref.~\cite{Agrawal:2025fsv} is.
In particular, it makes the following simplifying assumptions, motivated
primarily by the goal of eliminating the source terms in the generalized
Teukolsky system:
\begin{itemize}[leftmargin=*]
   \item For $s = \pm 1$, it describes electromagnetic perturbations with the
       gravitational perturbations set to zero, i.e., ``frozen.''
   \item For $s = \pm 2$, it describes gravitational perturbations with the
       electromagnetic perturbations \textit{constrained} rather than frozen.
       That is, the perturbed Maxwell field is not identically set to zero, but
       rather, satisfies a \textit{prescribed} equation of motion. Footnote~24
       of Ref.~\cite{Agrawal:2025fsv}, gives the prescription needed for the
       $s = +2$ equation to hold.
\end{itemize}

The subsequent analysis of Ref.~\cite{Agrawal:2025fsv} involves expressing the
wave equation in tetrads separately adapted to $\scrip$ and $\horp$;
see~Eqs.~(57)--(63) in Ref.~\cite{Agrawal:2025fsv}.
We will now show that a separate treatment of the two boundaries in this manner
is no longer necessary because of the geometric properties of our hyperboloidal
foliations.

Let us consider the wave equation expressed in the coordinates adapted to
$\scrip$, as given in Eq.~(67) in Ref.~\cite{Agrawal:2025fsv}:
\begin{equation} \label{eq:wave_eq}
    {}_{\scrip}T_s [\psi_s] = 0,
\end{equation}
where
\begin{equation}\label{eq:Ioperator}
    \begin{aligned}
        {}_{\scrip}T_s
            &=(r-M)^{-2s}\partial_r [(r-M)^{2s+2}\partial_r]
            \\[.2em]
    		&\quad +2\eth'\eth
    		-2[r^2\partial_r+(2s+1)r]\partial_u.
    \end{aligned}
\end{equation}
Expanding the spin-weighted curvature variable $\psi_s$ in spin-weighted spherical
harmonics as,
\begin{equation} \label{eq:harmonicExpansion}
	    \psi_s(u,r,\theta,\phi)
        =\sum_{\ell\geqslant |s|}^{\infty} \, \sum_{m=-\ell}^{\ell}
	    \psi_{s\ell m}(u,r)\,
        {}_sY_{\ell m}(x^{A}),
\end{equation}
where $x^{A} = \{\theta, \phi\}$ are the coordinates of the unit round metric
on the two-sphere, we find that Eq.~\eqref{eq:Ioperator} becomes:
\begin{equation} \label{eq:I_mode}
    \begin{split}
	&(r-M)^{-2s}\partial_r [(r-M)^{2s+2}\partial_r\psi_{s\ell m}]
	-\lambda_{s\ell} \, \psi_{s\ell m}
    \\[.2em]
	&\quad -2[r^2\partial_r+(2s+1)r]\partial_u\psi_{s\ell m}=0.
    \end{split}
\end{equation}
The angular eigenvalue convention is
\begin{equation}
  2\eth'\eth\,({}_sY_{\ell m})
  =-\lambda_{s\ell}\,({}_sY_{\ell m}), \quad  \lambda_{s\ell}=(\ell-s)(\ell+s+1),
  \label{eq:lambda}
\end{equation}
where $\eth$ and $\eth'$ are the standard ``edth'' operators on the unit two-sphere.

Our goal now is to express Eq.~\eqref{eq:Ioperator} in terms of our hyperboloidal
coordinates $(\tau,\rho)$,  and to show that the relevant physics at
\textit{both} boundaries, $\horp$ and $\scrip$, can be obtained without
recourse to the $\horp$-adapted wave equation given in Eq.~(68) of
Ref.~\cite{Agrawal:2025fsv}.  We do this next.

\subsection{\CT-symmetric hyperboloidal evolution system}

\begin{figure}[t]
    \includegraphics[width=\columnwidth]{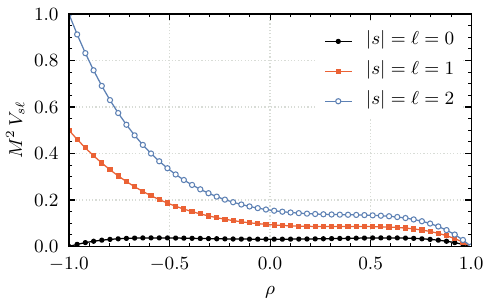}
    \caption{
        The effective potential $V_{s\ell}$ in the compactified domain $\rho
        \in [-1,1]$, for $|s| = \ell$, where $s>0$ and $\ell = 0$, 1, and 2.
    }
    \label{fig:eff_potential}
\end{figure}

We proceed to rewrite Eq.~\eqref{eq:I_mode} in terms of $\tau$ and $\rho$,
defined in Eqs.~\eqref{eq:tau_defn} and~\eqref{eq:rho_defn}, along with the
boost function $H$ in Eq.~\eqref{eq:H_choice_x}.
First, we note the operator relations:
\begin{equation}\label{eq:par_u_r}
  \partial_{u}|_r = \partial_{\tau}|_{\rho},
\end{equation}
and
\begin{equation}\label{eq:par_r_u}
      \partial_{r}|_u = \alpha(\rho) \, \partial_{\rho}|_{\tau}
                        + \beta(\rho) \, \partial_{\tau}|_{\rho},
\end{equation}
where we defined
\begin{equation}
    \alpha(\rho)
    =
    \frac{(1-\rho)^2}{2M},
    \quad
    \textrm{and}
    \quad
    \beta(\rho)
    =
    \frac{4(1-\rho)^2}{(1+\rho)^2(1+\rho^2)}.
    \label{eq:alpha_beta_direct}
\end{equation}
Next, we must rescale the variable $\psi_{s \ell m}$ by an appropriate
conformal factor to make the CT symmetry manifest. In particular, we define the
conformal factor
\begin{equation} \label{eq:conformal_fact}
    \Omega_{\text{CT}} = \frac{M}{r-M} = \frac{1-\rho}{1+\rho},
\end{equation}
in terms of which the conformally rescaled CT variable is defined as follows:
\begin{equation}\label{eq:psi_phi_rescaling_relation}
	\begin{split}
		\varphi_{s\ell m}
		&=
		\Omega_{\rm CT}^{-s} \, r \, (r-M)^s \, \psi_{s\ell m}\\
		&= 2M^{s+1}(1-\rho)^{-(2s+1)}(1+\rho)^{2s} \, \psi_{s \ell m}.
	\end{split}
\end{equation}
Substituting Eqs.~\eqref{eq:lambda}--\eqref{eq:alpha_beta_direct}, along with
Eq.~\eqref{eq:psi_phi_rescaling_relation}, into the near-$\scrip$ adapted wave
equation~\eqref{eq:I_mode}, we obtain the following regular compactified wave equation
for $\varphi_{s \ell m}$:
\begin{equation}
  [\partial_\tau^2
  +
  a \, \partial_{\tau\rho}
  -
  b \, \partial_\rho^2
  +
  g_s \, \partial_\tau
  +
  d_s \, \partial_\rho
  +
  V_{s\ell} ]
  \, \varphi_{s\ell m}
  =
  0,
  \label{eq:regular_phi_direct}
\end{equation}
where $a$, \dots, $V_{s\ell}$ are functions of $\rho$ with explicit forms:
\begin{subequations} \label{eq:def_a_to_V}
    \begin{align}
        a(\rho)
        &=
        \frac{\rho(1+\rho^2)}{2M},
        \label{eq:a_direct}
        \\
        b(\rho)
        &=
        \frac{(1-\rho^2)^2(1+\rho^2)^2}{64M^2},
        \label{eq:b_direct}
        \\
        g_s(\rho)
        &=
        \frac{1-\rho^2-2s\rho(1+\rho^2)}{4M},
        \label{eq:g_direct}
        \\
        d_s(\rho)
        &=
        \frac{(1-\rho^2)(1+\rho^2)^2(\rho+s)}{16M^2},
        \label{eq:d_direct}
        \\
        \begin{split}
            V_{s\ell}(\rho)
            &=
            \frac{(1 + \rho^2)^2}{32M^2}
            [2\ell(\ell+1)+1
            \\[.2em]
            &\quad \,
            -\rho^2-2s\rho-2s^2].
        \end{split}
        \label{eq:V_direct}
    \end{align}
\end{subequations}
All the preceding functions are smooth on the interval $\rho \in [-1,1]$.
In particular, in Fig.~\ref{fig:eff_potential}, we show the effective potential
$V_{s\ell}(\rho)$ for $|s| = \ell \in  \{0,\,1,\,2\}$, where $s \geqslant 0$.

To implement Eq.~\eqref{eq:regular_phi_direct} numerically, we write it in
first order form in both space and time. Defining the quantities
\begin{equation}\label{eq:pi_psi_defn}
	\pi_{s\ell m} = \partial_{\tau}\varphi_{s\ell m},
    \quad
    \textrm{and}
    \quad
    \chi_{s\ell m} = \partial_{\rho}\varphi_{s\ell m},
\end{equation}
we can re-express Eq.~\eqref{eq:regular_phi_direct} as the system of equations:
\begin{subequations}\label{eq:firstorder_bothspace_time}
	\begin{align}
		\partial_\tau \varphi_{s\ell m} &= \pi_{s\ell m}, \label{eq:pi_defn} \\
		\partial_{\tau}\chi_{s\ell m} &= \partial_{\rho}\pi_{s\ell m},\\
        \begin{split}
		\partial_{\tau}\pi_{s\ell m} &= - \, a \, \partial_{\rho}\pi_{s\ell m}
		+ b \, \partial_{\rho}\chi_{s\ell m}
        \\
        &\quad\, - g_{s} \, \pi_{s\ell m} - d_{s} \, \chi_{s\ell m} - V_{s\ell} \, \varphi_{s\ell m},
        \end{split}
	\end{align}
\end{subequations}
where, recall, $a$, \dots, $V_{s \ell}$ are functions of $\rho$ only.
This is the system of equations that we will evolve employing the numerical
methods to be described in Sec.~\ref{sec:num_methods}.

\CT{} covariance is manifest on the full system. The coefficient parities are
\begin{align}\label{eq:ct_manifest_coefs}
    \begin{split}
          a(-\rho)&=-a(\rho),
          \quad
          b(-\rho)=b(\rho), \\
          g_{-s}(-\rho)&=g_s(\rho),
          \quad
          d_{-s}(-\rho)=-d_s(\rho), \\
          &V_{-s,\ell}(-\rho)=V_{s\ell}(\rho).
    \end{split}
\end{align}

We can investigate how the perturbations $\varphi_{s \ell m}$, $\pi_{s \ell m}$,
and $\chi_{s \ell m}$, transform under the CT inversion.
Define the operation,
\begin{equation}
  (Rf)(\rho) = f(-\rho).
\end{equation}
Then the differential operator in Eq.~\eqref{eq:regular_phi_direct}, denoted as $\mathcal L_{s \ell}$, satisfies
\begin{equation} \label{eq:CT_intertwiner_direct}
    \mathcal L_{-s,\ell}R
    =
    R\mathcal L_{s \ell}.
\end{equation}
Hence, if $\varphi_{s\ell m}$ solves the spin-$s$ equation, then
\begin{equation}
    \varphi_{-s,\ell m}(\tau,\rho)
    =
    \varphi_{s\ell m}(\tau,-\rho),
\end{equation}
solves the spin-$(-s)$ equation with the same $\ell$ and $m$.
Thus, the CT action,
\begin{equation} \label{eq:CT_action}
    (s,\rho) \mapsto (-s,-\rho),
\end{equation}
can be summarized as follows,
\begin{subequations} \label{eq:manifest_CT_phi_hyp}
    \begin{align} 
        \varphi_{s\ell m}(\tau,\rho)\label{eq:CT_action_phi}
        &\mapsto
        \varphi_{-s,\ell m}(\tau,-\rho),
        \\
		\pi_{s\ell m}(\tau,\rho)\label{eq:CT_action_pi}
        &\mapsto
        \pi_{-s,\ell m}(\tau,-\rho),
        \\
		\chi_{s\ell m}(\tau,\rho)\label{eq:CT_action_psi}
		&\mapsto
		-\chi_{-s,\ell m}(\tau,-\rho).
    \end{align}
\end{subequations}
Consequently, if CT-symmetric initial data obeys
\begin{subequations}\label{eq:CT_symmetric_data_phi_hyp}
    \begin{align}
        \varphi_{-s,\ell m}(0,\rho)
        &=
        \varphi_{s \ell m}(0,-\rho),
        \\
        \pi_{-s,\ell m}(0,\rho)
        &=
        \pi_{s \ell m}(0,-\rho),
        \\
		\chi_{-s,\ell m}(0,\rho)
		&=
		-\chi_{s \ell m}(0,-\rho),
    \end{align}
\end{subequations}
then the continuum evolution preserves these relations.

\subsection{\NP{} and Aretakis charges} \label{sec:charges_hyperboloidal_ct}

Agrawal et~al.~\cite{Agrawal:2025fsv} derived expressions for the \NP{} and
Aretakis charges by expanding $\psi_s$
in terms of near-$\scrip$ and near-$\horp$ modes separately. In particular, the
near-$\scrip$ modes were expanded as,
\begin{equation}\label{eq:scri_exp_donnay}
    \psi_s \sim \frac{1}{(r-M)^{2s+1}}
    \sum_{n=0}^{\infty}\frac{\psi_s^{(n)}(u,x^A)}{(r-M)^n}
    \equiv \psi_s(u,r,x^A),
\end{equation}
while the near-$\horp$ modes were expanded using the shifted radial coordinate
$x$, defined in Eq.~\eqref{eq:shifted_r}, as,
\begin{equation}\label{eq:hhplus_exp_donnay}
    \psi_s \sim
    \sum_{n=0}^{\infty}\hat{\psi}_s^{(n)}(v,x^A)
    \left(\frac{x}{M}\right)^n
    \equiv \hat{\psi}_s(v,x,x^A),
\end{equation}
where $x^{A} = \{\theta, \phi\}$ are the coordinates of the unit round metric
on the two-sphere.
By further expanding Eqs.~\eqref{eq:scri_exp_donnay}
and~\eqref{eq:hhplus_exp_donnay} in terms of the spin-weighted spherical
harmonics ${}_{s} Y_{\ell m}(x^A)$ as follows:
\begin{subequations}
    \begin{align}
        \psi_s^{(n)}(u,x^A) &= \sum_{\ell\geqslant |s|}^{\infty}
        \, \sum_{m=-\ell}^{\ell}
        \, \psi_{s \ell m}^{(n)}(u)
        \, {}_sY_{\ell m}(x^A),
        \label{eq:NP_expansion_ACD} \\
        \hat{\psi}^{(n)}_s(v,x^A)
        &=
        \sum_{\ell\geqslant |s|}^{\infty}
        \, \sum_{m=-\ell}^{\ell}
        \, \hat{\psi}^{(n)}_{s\ell m}(v)
        \, {}_sY_{\ell m}(x^A),
    \label{eq:Aretakis_mode_expansion}
\end{align}
\end{subequations}
the following expressions were obtained for the \NP{} and Aretakis charges:
\begin{subequations}
    \begin{align} \label{eq:NP_charge_ACD}
        \begin{split}
            {}_sN_{\ell m}
            &=
            \psi_{s\ell m}^{(\ell-s+1)}
            +
            \frac{2\ell+1}{\ell-s+1}M\psi_{s\ell m}^{(\ell-s)}
            \\
            &\quad +
            \frac{\ell+s}{\ell-s+1}M^2\psi_{s\ell m}^{(\ell-s-1)},
        \end{split}
    \end{align}
    and
    \begin{align} \label{eq:Aretakis_charge_ACD}
        \begin{split}
            {}_sA_{\ell m}
            &=
            \hat{\psi}_{s\ell m}^{(\ell-s+1)}
            +
            \frac{2\ell+1}{\ell-s+1}
            \hat{\psi}_{s\ell m}^{(\ell-s)}
            \\
            &\quad +
            \frac{\ell+s}{\ell-s+1}
            \hat{\psi}_{s\ell m}^{(\ell-s-1)},
        \end{split}
    \end{align}
\end{subequations}
respectively.
The charges satisfy the conservation laws:
\begin{subequations}
	\begin{equation}\label{eq:np_original_cons}
		\partial_u ({}_sN_{\ell m}) = 0,
	\end{equation}
	\textrm{and}
	\begin{equation}\label{eq:ar_original_cons}
		\partial_v ({}_sA_{\ell m}) = 0,
	\end{equation}
\end{subequations}
for $\ell \geqslant |s|$.
Our goal now is to express Eqs.~\eqref{eq:NP_charge_ACD}
and~\eqref{eq:Aretakis_charge_ACD} in our hyperboloidal coordinates
$(\tau, \rho)$.
\subsubsection{\NP{} charges in hyperboloidal coordinates}

We begin by introducing the quantity
\begin{equation}\label{eq:qp_defn}
    q_+ = \Omega_{\text{CT}} = \frac{1-\rho}{1+\rho},
\end{equation}
[a renaming of the conformal factor~\eqref{eq:conformal_fact}] and
defining
\begin{equation}\label{eq:defn_fplus}
    F^{+}_{s \ell m}(u, q_+) = \frac{\varphi_{s \ell m}}{1+q_+}.
\end{equation}
Combining Eqs.~\eqref{eq:psi_phi_rescaling_relation} and~\eqref{eq:defn_fplus}, we find:
\begin{equation}\label{eq:psi_interms_phi_fplus}
\psi_{s \ell m} = M^{-s - 1} \, q_{+}^{2s+1} \, F^{+}_{s \ell m}(u,q_+).
\end{equation}
In addition, the near-$\scrip$ expansion of $\psi_{s\ell m}$, as given in
Eq.~\eqref{eq:scri_exp_donnay}, takes the form:
\begin{equation}\label{eq:psi_scri}
    \psi_{s \ell m} = \sum_{n=0}^{\infty}
    M^{-2s-1-n} \, q_+^{2s+1+n} \, \psi_{s \ell m}^{(n)}.
\end{equation}
Substituting Eq.~\eqref{eq:psi_interms_phi_fplus} into Eq.~\eqref{eq:psi_scri},
we find:
\begin{equation}\label{eq:Fplus_psin_exp}
    F^{+}_{s\ell m} = \sum_{n=0}^{\infty} M^{-s-n} \, \psi_{s \ell m}^{(n)} \, q_{+}^{n}.
\end{equation}
By comparing the foregoing equation with the formal expansion of $F^{+}_{s \ell m}(u,q_+)$
around $\scrip$, i.e., for small $q_+$,
\begin{equation} \label{eq:Fplus_exp}
    F^{+}_{s\ell m}(u,q_+) = \sum_{n=0}^{\infty}
    F^{+,\,(n)}_{s\ell m}(u)\,q_+^n,
\end{equation}
where
\begin{subequations}\label{eq:Fplus_exp_full}
    \begin{align}
        F^{+,\,(n)}_{s\ell m}(u)
            &=
            \frac{1}{n!}
            \left.
            \left(\left.\partial_{q_+}\right|_u\right)^n
            F^+_{s\ell m}
            \right|_{q_+=0},
        \\
        \left.\partial_{q_+}\right|_u
            &=
        -\frac{(1+\rho)^2}{2}\partial_\rho
        -
        \frac{4M}{1+\rho^2}\partial_\tau,
    \end{align}
\end{subequations}
we identify
\begin{equation}
    \psi_{s\ell m}^{(n)}
    =
    M^{s+n} \, F^{+,\,(n)}_{s\ell m}.
    \label{eq:psi_modes_Fplus}
\end{equation}
We impose that $\psi_{s\ell m}^{(n)} = 0$ for $n < 0$.

We can now substitute Eq.~\eqref{eq:psi_modes_Fplus} into
Eq.~\eqref{eq:NP_charge_ACD} to find the final expression for the \NP{} charges
in our hyperboloidal coordinates:
\begin{equation}
  \begin{split}
    {}_sN_{\ell m}
    =
    M^{\ell+1}
    &\left[
        F^{+,\,(n_{\ell s}+1)}_{s\ell m}
        +
        \frac{2\ell+1}{n_{\ell s}+1}
        F^{+,\,(n_{\ell s})}_{s\ell m}
    \right. \\
      &\left. +\frac{\ell+s}{n_{\ell s}+1}
        F^{+,\,(n_{\ell s}-1)}_{s\ell m}
    \right]\bigg|_{\scrip},
  \end{split}
    \label{eq:NP_charge_Fplus}
\end{equation}
where we defined
\begin{equation}\label{eq:nls_defn}
  n_{\ell s} = \ell - s.
\end{equation}
Finally, the conservation law \eqref{eq:np_original_cons} takes the form:
\begin{equation}\label{eq:np_cons}
	\partial_{\tau}({}_s N_{\ell m}) = 0.
\end{equation}
\subsubsection{Aretakis charges in hyperboloidal coordinates}

We begin by introducing the quantity
\begin{equation}\label{eq:qm_defn}
q_- = \Omega_{\text{CT}}^{-1} = \frac{1+\rho}{1-\rho},
\end{equation}
and defining,
\begin{equation}\label{eq:defn_fminus}
  F^{-}_{s \ell m}(v, q_-) = \frac{\varphi_{-s, \ell m}}{1+q_-}.
\end{equation}
Combining Eqs.~\eqref{eq:psi_phi_rescaling_relation} (with the replacement $s
\rightarrow -s$) and \eqref{eq:defn_fminus}, we find:
\begin{equation}\label{eq:psi_interms_phi_fminus}
\psi_{-s, \ell m} = M^{s-1} \, q_{-}^{2s} \, F^{-}_{s \ell m}.
\end{equation}
We can further relate the spin-reversed field $\psi_{-s, \ell m}$ to the near-$\horp$ modes $\hat{\psi}_{s \ell m}$
as,
\begin{equation}\label{eq:psihat_psi_nh_rel}
    \hat{\psi}_{s \ell m} = M^{-2s} \, q_{-}^{-2s} \, \psi_{-s,\ell m},
\end{equation}
which is a consequence of transforming between the $\scrip$- and $\horp$-adapted tetrads in Ref.~\cite{Agrawal:2025fsv}.
Thus, Eq.~\eqref{eq:psi_interms_phi_fminus} can be expressed as,
\begin{equation}\label{eq:psihat_interms_phi_fminus}
  \hat{\psi}_{s \ell m} = M^{-s-1}F^{-}_{s \ell m}.
\end{equation}

Furthermore, the near-$\horp$ expansion of $\hat{\psi}_{s\ell m}$, as given by
Eq.~\eqref{eq:hhplus_exp_donnay}, takes the form:
\begin{equation}\label{eq:psihat_nh}
  \hat{\psi}_{s \ell m} = \sum_{n=0}^{\infty} \hat{\psi}_{s \ell m}^{(n)} \, q_{-}^{n}.
\end{equation}
Substituting Eq.~\eqref{eq:psihat_interms_phi_fminus} into Eq.~\eqref{eq:psihat_nh}, we obtain
\begin{equation}\label{eq:Fminus_psihatn_exp}
    F^{-}_{s\ell m} = \sum_{n=0}^{\infty} M^{s+1} \, \hat{\psi}_{s \ell m}^{(n)} \, q_{-}^{n}.
\end{equation}
By comparing the foregoing equation with the formal expansion of $F^{-}_{s \ell m}(v,q_{-})$
around $\horp$, i.e., for small $q_{-}$,
\begin{equation}\label{eq:Fminus_exp}
  F^{-}_{s\ell m}(v,q_-) = \sum_{n=0}^{\infty}
  F^{-,\,(n)}_{s\ell m}(v)\,q_-^n,
\end{equation}
where
\begin{subequations}\label{eq:Fminus_exp_full}
    \begin{align}
    F^{-,\,(n)}_{s\ell m}(v)
    &=
    \frac{1}{n!}
    \left.
    \left(\left.\partial_{q_-}\right|_v\right)^n
    F^-_{s\ell m}
    \right|_{q_-=0},
    \\
    \left.\partial_{q_-}\right|_v
    &=
    \frac{(1-\rho)^2}{2}\partial_\rho
    -
    \frac{4M}{1+\rho^2}\partial_\tau,
    \end{align}
\end{subequations}
we identify
\begin{equation}\label{eq:psihat_n_fminus_n}
    \hat{\psi}_{s \ell m}^{(n)} = M^{-s-1} F^{-,\,(n)}_{s \ell m}.
\end{equation}
We impose that $\hat{\psi}_{s\ell m}^{(n)} = 0$ for $n < 0$.

We can now substitute Eq.~\eqref{eq:psihat_n_fminus_n} into
Eq.~\eqref{eq:Aretakis_charge_ACD} to find the final expression for the
Aretakis charges in our hyperboloidal coordinates:
\begin{equation}\label{eq:Aretakis_charge_Fminus}
  \begin{split}
    {}_sA_{\ell m}
    =
    M^{-s-1}
    &\left[
        F^{-,\,(n_{\ell s}+1)}_{s\ell m}
        +
        \frac{2\ell+1}{n_{\ell s}+1}
        F^{-,\,(n_{\ell s})}_{s\ell m}
        \right. \\
        &\left. +
        \frac{\ell+s}{n_{\ell s}+1}
        F^{-,\,(n_{\ell s}-1)}_{s\ell m}
    \right] \bigg|_{\horp},
  \end{split}
\end{equation}
where $n_{\ell s} = \ell -s $; see Eq.~\eqref{eq:nls_defn}.
Finally, the conservation law \eqref{eq:ar_original_cons} takes the form:
\begin{equation}\label{eq:ar_cons}
	\partial_{\tau}({}_s A_{\ell m}) = 0.
\end{equation}

\subsubsection{Matching of \NP{} and Aretakis charges in hyperboloidal coordinates}

The CT symmetry of the evolution system is given by
Eq.~\eqref{eq:manifest_CT_phi_hyp}. From Eqs.~\eqref{eq:qp_defn} and
\eqref{eq:qm_defn}, we also have that $q_-(\rho)=q_+(-\rho)$, which implies
that $F^-_{s\ell m}(v,q_-)=F^+_{s\ell m}(u,q_+)$, after identifying the
corresponding CT-related cuts of $\horp$ and $\scrip$.
Hence, the square brackets in Eqs.~\eqref{eq:NP_charge_Fplus}
and~\eqref{eq:Aretakis_charge_Fminus} are identical, and we get:
\begin{equation}
    {}_sN_{\ell m}
    =
    M^{\ell+s+2}\,{}_sA_{\ell m},
    \qquad
    \ell \geqslant |s|.
    \label{eq:NP_Aretakis_matching_hyp}
\end{equation}
This is the hyperboloidal-coordinate form of the CT charge matching,
and it is the natural boundary diagnostic for the bulk CT symmetry.
Equation~\eqref{eq:NP_Aretakis_matching_hyp} is the main analytical result of
our work.

\subsection{Energy balance} \label{sec:energy_balance}

For our numerical simulations, it will be useful to obtain an energy balance
equation. We derive it here.

We begin by multiplying the wave equation~\eqref{eq:regular_phi_direct} by $\pt
\varphi_{s \ell m}$, followed by a rearrangement of various terms by means of the product and
chain rules. This yields the corresponding energy balance equation for the
field $\varphi_{s\ell m}$:
\begin{equation}\label{eq:ebal_eqn}
  \partial_{\tau}e(\tau, \rho) + \partial_{\rho}j(\tau, \rho) = -S(\tau, \rho),
\end{equation}
where we defined,
\begin{subequations}
    \begin{align}
        \begin{split}
        e(\tau,\rho) &= \frac{1}{2} \, [\pi^2(\tau,\rho)
            + b(\rho) \, \chi^2(\tau,\rho)
            \\
            &\quad + V(\rho) \, \varphi^2(\tau,\rho)],
        \label{eq:e_defn}
        \end{split}
        \\[2ex]
        j(\tau,\rho) &= \frac{1}{2} \pi(\tau,\rho) \,
        [ a(\rho) \, \pi(\tau,\rho)
          - 2 b(\rho) \, \chi(\tau,\rho) ],
\end{align}
and,
\begin{align}\label{eq:S_defn}
    \begin{split}
        S(\tau, \rho) &= \frac{1}{2} \pi(\tau, \rho)
        \left\{
            2  [b'(\rho) + d(\rho)]  \, \chi(\tau,\rho)
            \right.
            \\
            &\quad\left. - [a'(\rho) - 2g(\rho)] \, \pi(\tau,\rho)
        \right\}.
    \end{split}
\end{align}
\end{subequations}
Here we omitted the subscripts $s$, $\ell$, and $m$ to lighten the
notation, and used primes to denote a derivative with respect to $\rho$.

By defining the energy functional as,
\begin{equation}\label{eq:E_from_e}
  E(\tau) = \int_{-1}^{1} e(\tau,\rho) \, \dd \rho ,
\end{equation}
we can integrate the energy balance equation~\eqref{eq:ebal_eqn} with respect
to $\rho$ to obtain the rate of change of $E(\tau)$:
\begin{equation}\label{eq:dE_from_js}
    \frac{\dd E}{\dd \tau} = -\int_{-1}^{1} (\partial_{\rho}j + S) \, \dd \rho
                           = \Delta j - \int_{-1}^{1} S \, \dd \rho,
\end{equation}
where we defined, $\Delta j(\tau) = j(\tau, \rho = -1) - j(\tau, \rho = 1)$, i.e.,
\begin{equation}\label{eq:Delta_j}
		\Delta j = -\frac{1}{2M}
        \left[
            \pi^2 (\tau, \rho = 1) + \pi^2 (\tau, \rho = -1)
        \right].
\end{equation}
Equation~\eqref{eq:dE_from_js} splits the energy exchange into two parts: the
boundary term $\Delta j$, which is the energy flux through $\horp$ and
$\scrip$, and the integral term, which accounts for energy transfer in the
bulk.

Integrating Eq.~\eqref{eq:dE_from_js} once with respect to $\tau$, we obtain
the time-integrated balance identity:
\begin{equation}\label{eq:E_from_js}
	E(\tau) = E(0) - \int_{0}^{\tau} \mathcal{F}(\xi) \, \dd\xi,
\end{equation}
where we defined,
\begin{equation}\label{eq:F_for_E_js}
		\mathcal{F}(\xi) = - \Delta j(\xi) + \int_{-1}^{1} S(\xi, \rho) \, \dd \rho.
\end{equation}
The expressions~\eqref{eq:E_from_e} and~\eqref{eq:E_from_js} for $E(\tau)$ are
symmetric under the CT action~\eqref{eq:CT_action}, as can be verified using
Eqs.~\eqref{eq:ct_manifest_coefs}
and~\eqref{eq:CT_action_phi}-\eqref{eq:CT_action_psi}.

The difference between Eqs.~\eqref{eq:E_from_e} and~\eqref{eq:E_from_js},
which vanishes analytically, provides an useful numerical consistency check of our code.
We expect the residual to converge to zero at the order of our numerical scheme.
This does indeed happen as we show in Appendix~\ref{app:num_diag}.

Finally, because of the integral term involving $S(\tau,\rho)$
in Eq.~\eqref{eq:F_for_E_js}, $E(\tau)$ is generally \textit{not} expected to be
monotone.

\section{Numerical methods} \label{sec:num_methods}

In Sec.~\ref{sec:wave_equations} we obtained the spin-weighted wave equation in
hyperboloidal coordinates adapted to the CT symmetry.
In this section, we present the numerical methods we will use to evolve
Eq.~\eqref{eq:firstorder_bothspace_time} in time and to compute the \NP{},
Eq.~\eqref{eq:NP_charge_Fplus}, and Aretakis,
Eq.~\eqref{eq:Aretakis_charge_Fminus}, charges.

\subsection{Grid discretization and time evolution}
\label{sec:num_methods:gdte}

We discretize Eq.~\eqref{eq:firstorder_bothspace_time} using sixth-order,
seven-point finite differences, centered in the interior and shifted near the
endpoints~\cite{Fornberg:1988}. The resulting system has the form
$\partial_\tau\mathbf{u}=\mathbf{L}\mathbf{u}$, where $\mathbf{u}$ are the grid
values of the variables $(\pi_{s \ell m},\varphi_{s \ell m},\chi_{s \ell m})$,
and $\mathbf{L}$ is time independent.

We evolve this system with fourth-order symmetric Hermite (H4)
integration~\cite{Markakis:2019,OBoyle:2022,Markakis:2023pfh}. A cubic Hermite
interpolant uses the right-hand side and its time derivative at both ends of
each step. The resulting endpoint quadrature~\cite{Lanczos:1956,Dyche:1956}
gives
\begin{equation}\label{eq:hermite_h4}
    \begin{split}
        \mathbf{u}_{n+1} &= R_4(\Delta\tau \, \mathbf{L}) \, \mathbf{u}_n,\\
        R_4(z) &= \frac{1+z/2+z^2/12}{1-z/2+z^2/12}.
    \end{split}
\end{equation}

This $[2/2]$ Pad\'e approximation to the exponential is time symmetric and
$A$-stable~\cite{Ehle:1973}, allowing time steps to be chosen for accuracy
without the explicit Courant restriction on the clustered grid. We evaluate the
update through two conjugate factors, reusing a single banded LU factorization
at fixed step size. Grid construction and evolution use QD double-double
arithmetic~\cite{Hida:2001} (about 31 decimal digits) to limit round-off
contamination of the small late-time fields.

\subsection{Analytical adaptive mesh refinement}
\label{sec:num_methods:amr}

\begin{figure}[t]
    \includegraphics{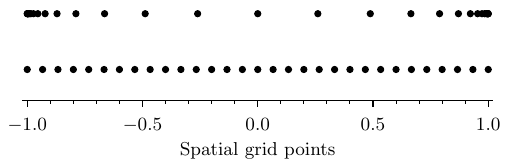}
    \caption{Analytical mesh refinement: uniform spacing in $y$ (bottom)
    and the mapped grid~\eqref{eq:amr_tanh} with $\kappa = 4$ (top),
    concentrating resolution near $\horp$ and $\scrip$.}
    \label{fig:amr}
\end{figure}

To resolve steep gradients near the horizon, $\horp$, and null infinity,
$\scrip$, we use analytical mesh
refinement~\cite{Ansorg:2003,PanossoMacedo:2014,PanossoMacedo:2022fdi}.
More specifically, a uniform computational grid in $y$ is mapped using
hyperbolic-tangent stretching~\cite{Vinokur:1983},
\begin{equation} \label{eq:amr_tanh}
    \rho = \frac{\tanh(\kappa y)}{\tanh\kappa},
    \qquad y \in [-1,1], \quad \kappa = 4.
\end{equation}
The map clusters points at both boundaries while preserving CT reflection symmetry;
see Fig.~\ref{fig:amr}.

\subsection{Initial data}
\label{sec:num_methods:id}

We use the following momentarily-static Gaussian initial data:
\begin{subequations}\label{eq:ic_num}
    \begin{align}
        \varphi_{s \ell m}(\tau = 0, \rho) &= \ee^{-(\rho-\rho_0)^2/(2\sigma^2)}\label{eq:phi_ic},\\[.3em]
        \begin{split}
        \chi_{s \ell m}(\tau = 0, \rho) &= \partial_\rho \varphi_{s \ell m}(\tau = 0, \rho)
                              \\&= \frac{\rho_0 - \rho}{\sigma^2} \, \varphi_{s \ell m}(\tau = 0, \rho),
    \end{split} \\[.2em]
        \pi_{s \ell m}(\tau = 0, \rho) &= \partial_\tau \varphi_{s \ell m}(\tau = 0, \rho) = 0,
    \end{align}
\end{subequations}
where $\rho_0$ and $\sigma$ denote the peak and the width of the Gaussian, respectively;
for $\rho_0 = 0$ the initial data is CT-symmetric. We generally use $\sigma =
0.1$ to evolve our system  since it ensures that the initial Gaussian is, in
practice, compactly supported away from the boundaries, $\rho = \pm 1$, with
one exception described in Sec.~\ref{sec:num_methods:charges}.

\subsection{Computation of the \NP{} and Aretakis charges}
\label{sec:num_methods:charges}

We end this section with two remarks on our numerical computation of the
\NP{} and Aretakis charges, using Eqs.~\eqref{eq:NP_charge_Fplus}
and~\eqref{eq:Aretakis_charge_Fminus}, respectively.

First, although a direct computation of $F^{\pm,\,(n)}_{s\ell m}$, as defined in
Eqs.~\eqref{eq:Fplus_exp} and~\eqref{eq:Fminus_exp}, appears to require both
spatial and time derivatives, only the former are in fact needed.
In particular, the time derivatives can be eliminated using the wave
equation~\eqref{eq:regular_phi_direct}, along with the fact that our evolution
code naturally records $\pi_{s \ell m}$, defined in Eq.~\eqref{eq:pi_psi_defn},
at each time step. This allows us to compute the charges on each time slice
separately, using \textit{only} spatial derivatives. We elaborate on this in
Appendix~\ref{app:elim_td}.

Second, when computing the charges, we use a wider initial Gaussian, with
$\sigma = 0.3$. This ensures sufficiently large field amplitudes at the
boundaries preventing taking multiple spatial derivative from becoming
numerically ill-conditions.
Even so, twelfth-order-accurate finite-difference stencils were
required to obtain reliable results.

\section{Results} \label{sec:results}

We now present our numerical results.
We work in units where $M = 1$.
All of our results were obtained using spatial and temporal step sizes $\dd y
= 10^{-4}$ and $\dd \tau = 0.06M$, referred to as the ``production values''.
Unless specified otherwise, we assume $\ell = |s|$.
In Appendix~\ref{app:num_diag}, we present the numerical tests we
did to validate our code.

\subsection{Couch--Torrence symmetry of the fields} \label{sec:results:ct}

\begin{figure}[t]
    \includegraphics[width=\columnwidth]{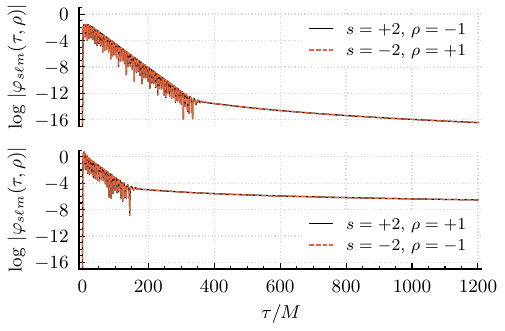}
    \caption{
        The field variable $\varphi_{s \ell m}$ evolved from CT-symmetric
        initial data for perturbations of spin-weight $s = 2$ (solid line) and
        $s = - 2$ (dashed line), extracted at $\rho = \pm1$. The waveforms
        pleasantly group together into CT-symmetric pairs (top and bottom panels) in
        conformity with the CT action~\eqref{eq:manifest_CT_phi_hyp}.
    }
    \label{fig:ctsym_fields_spm2}
\end{figure}

In Fig.~\ref{fig:ctsym_fields_spm2}, we illustrate the CT action given by
Eq.~\eqref{eq:manifest_CT_phi_hyp} on the field variable $\varphi_{s\ell m}$,
evolved from CT-symmetric initial data with compact support away from the
boundaries.
In particular, we consider gravitational perturbations, $|s| = 2$, and the value
of $\varphi_{s \ell m}$ at $\scrip$ ($\rho = 1$) and $\horp$ ($\rho = -1$),
as functions of $\tau$. According to Eq.~\eqref{eq:manifest_CT_phi_hyp}, we expect
that: $\varphi_{22m}(\tau,-1) = \varphi_{-2,2m}(\tau,1)$ and
$\varphi_{22m}(\tau,1) = \varphi_{-2,2m}(\tau,-1)$. We confirm this expectation
in Fig.~\ref{fig:ctsym_fields_spm2}, in the top and bottom panels, respectively.

\begin{figure}[t]
    \includegraphics[width=\columnwidth]{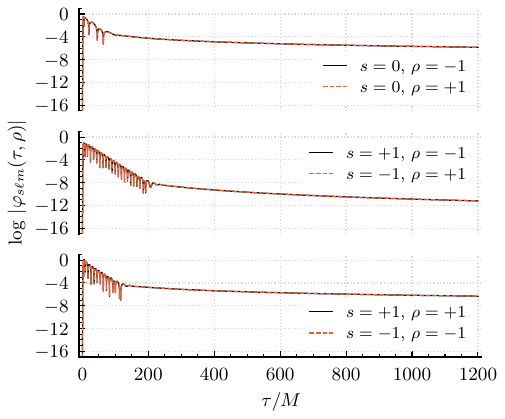}
    \caption{
        The field variable $\varphi_{s \ell m}$ evolved from CT-symmetric
        initial data for perturbations of spin-weight values $s=0$ (top panel)
        and $|s|=1$ (middle and bottom panels) extracted at $\rho = \pm 1$.
        In the latter case, we indicate the $s = 1$ and $s = - 1$ with solid
        and dashed lines, respectively. Here, as with the gravitational case $|s|=2$
        shown in Fig.~\ref{fig:ctsym_fields_spm2}, all waveforms come in
        CT-symmetric pairs related by the CT
        action~\eqref{eq:manifest_CT_phi_hyp}.
    }
    \label{fig:ctsym_fields_s0andpm1}
\end{figure}

We repeated the same exercise in Fig.~\ref{fig:ctsym_fields_s0andpm1} for
scalar perturbations ($s=0$, top panel) and vector perturbations ($|s|=1$,
middle and bottom panels), and found, once again, that the
waveforms conform to the CT action~\eqref{eq:manifest_CT_phi_hyp}.

\subsection{Tails} \label{sec:results:tails}

We now study the leading order late-time power-law tails of the field variable
$\varphi_{s\ell m}$ with respect to the hyperboloidal time $\tau$.
We define the local power index,
\begin{equation}\label{eq:lpi_defn}
	p(\tau, \rho) = \frac{\partial \ln \vert \varphi_{s \ell m}(\tau,\rho)\vert}{\partial \ln \tau}
    = \tau\,\frac{\pi_{s \ell m}(\tau,\rho)}{\varphi_{s \ell m}(\tau,\rho)},
\end{equation}
which furnishes the tail decay exponent asymptotically, i.e., as $\tau \to \infty$,
determined by the initial data used to evolve the
system~\eqref{eq:firstorder_bothspace_time}.
We analyze the decay rates for various types of initial data.

Our analysis is guided by Angelopoulos~et~al.~\cite{Angelopoulos:2018uwb} (and
the references therein), where the precise late-time asymptotics of the scalar
wave equation on the extremal \RN{} background were obtained.
Adopting their terminology, we study two types of initial data:
\begin{itemize}[leftmargin=*]
    \item \textit{Type~B}: Compactly supported data away from both boundaries
        $\scrip$ and $\horp$. We realize this by choosing $\sigma = 0.1$ for
        the initial Gaussian \eqref{eq:phi_ic}.
    \item \textit{Type~C}: Non-compactly supported data that extends to both
        boundaries $\scrip$ and $\horp$. This is realized by choosing $\sigma =
        0.3$ for the initial Gaussian \eqref{eq:phi_ic}.
\end{itemize}
We only consider CT-symmetric data, which can be categorized into either one of
the two types above. As such, we do not consider the remaining initial data
types A and D given in Ref.~\cite{Angelopoulos:2018uwb}.

\begin{figure}[t]
	\includegraphics[width=\columnwidth]{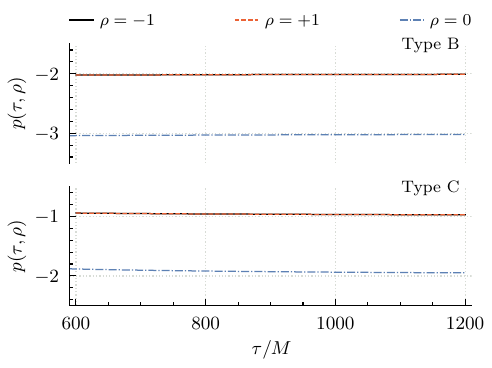}
	\caption{The local power index $p$ of $\varphi_{s\ell m}$
        for $s = 0$, evaluated at $\rho = \{0, \pm 1\}$, for CT-symmetric
        initial data of types B and C, as a function of the hyperboloidal time
        $\tau$. These results agree with the analytic predictions of
        Ref.~\cite{Angelopoulos:2018uwb}; see~Table~\ref{tab:decay_rates_s0}.
    }
	\label{fig:lpi_s0_ver}
\end{figure}

We first validate our hyperboloidal framework in the scalar case, $s = 0$, by
computing the decay rates for initial data of types B and C and comparing them
against the analytical results given in Ref.~\cite{Angelopoulos:2018uwb}, Table~2.
Figure~\ref{fig:lpi_s0_ver} shows the local power index $p$, computed at the
locations $\rho = \{0, \pm1\}$, for CT-symmetric initial data of type B (top
panel) and type C (bottom panel).
We find excellent agreement with the results of
Ref.~\cite{Angelopoulos:2018uwb}, as shown in Table~\ref{tab:decay_rates_s0}.

\begin{table}[t]
	\caption{The numerically computed local power index $p$ of $\varphi_{s\ell m}$
		for $s = 0$, evaluated at $\rho = \{0, \pm1\}$ and $\tau/M = 1200$,
		for CT-symmetric initial data of types B and C, compared with the
		analytical results of Ref.~\cite{Angelopoulos:2018uwb}.
		The agreement with the analytical prediction validates our numerical
		framework.
	}
	\label{tab:decay_rates_s0}
	\begin{ruledtabular}
		\begin{tabular}{lcccc}
			& \multicolumn{2}{c}{Type B} & \multicolumn{2}{c}{Type C} \\
			\cline{2-3} \cline{4-5}
			Location & Analytical & Numerical & Analytical & Numerical \\
			\hline
			$\rho = \pm 1$ & $-2$ & $-2.009$ & $-1$ & $-0.972$ \\
			$\rho = 0$     & $-3$ & $-3.021$ & $-2$ & $-1.949$ \\
		\end{tabular}
	\end{ruledtabular}
\end{table}

\begin{figure}[t]
	\includegraphics[width=\columnwidth]{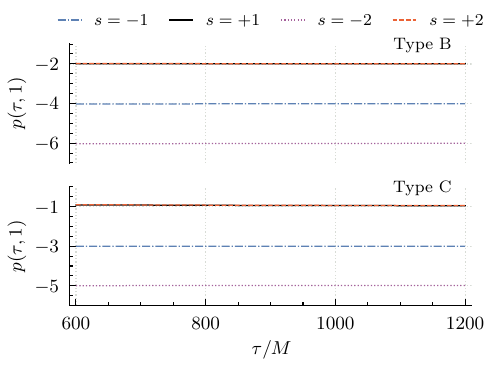}
	\caption{The local power index $p$ of $\varphi_{s\ell m}$
        for $s \in \{\pm 1, \pm 2\}$, evaluated at $\rho = 1$, i.e., at
        $\scrip$, for CT-symmetric initial data of types B and C, as a function of the hyperboloidal time $\tau$.
        The asymptotic decay rates are shown in Table~\ref{tab:decay_rates_s12}.
		}
	\label{fig:lpi_s12}
\end{figure}

\begin{table}[t]
	\caption{Local power index $p$
        for $s \in \{\pm 1, \pm 2\}$ and $\ell = |s|$, evaluated at $\rho = 1$, i.e., at
        $\scrip$, and $\tau/M = 1200$, for CT-symmetric initial data of types B
        and C, which provides the late-time tail decay exponent.
        The corresponding decay rates at $\horp$ can be obtained through the CT
        action \eqref{eq:CT_action}.
	}
	\label{tab:decay_rates_s12}
	\begin{ruledtabular}
		\begin{tabular}{lcc}
			$s$ & Type B & Type C \\
			\hline
			$-1$ & $-4.008$ & $-2.998$ \\
			$+1$ & $-1.994$ & $-0.959$ \\
			$-2$ & $-6.010$ & $-4.990$ \\
			$+2$ & $-1.991$ & $-0.953$ \\
		\end{tabular}
	\end{ruledtabular}
\end{table}

Next, we consider the decay rates for the electromagnetic, $s = \pm 1$, and
gravitational, $s = \pm 2$, cases. We are unaware of late-time asymptotic
predictions for these fields using the equations of
Ref.~\cite{Agrawal:2025fsv}.
In Fig.~\ref{fig:lpi_s12}, we show the local power index $p$ as a function of
the hyperboloidal time $\tau$, computed at $\rho = 1$, i.e., at $\scrip$, for
CT-symmetric initial data of type B (top panel) and type C (bottom panel); the
corresponding asymptotic decay rates are presented in
Table~\ref{tab:decay_rates_s12}. The decay rates at $\horp$ can be obtained
through the CT action~\eqref{eq:CT_action}.

These numerical results suggest the following expression for the asymptotic
decay rate at $\rho = \pm 1$, i.e., the local power index $p$ as $\tau \to
\infty$:
\begin{equation} \label{eq:asympt_decay_expr}
	p(\tau,\rho) \xrightarrow{\tau \to \infty} \rho s - \ell - 2 + \mu, \quad \rho = \pm 1,
\end{equation}
where $\mu = 0$ and $\mu = 1$ correspond to data of types B and C, respectively.
Note that Eq.~\eqref{eq:asympt_decay_expr} is invariant under the
CT-action~\eqref{eq:CT_action}.
This is yet another manifestation of the CT-symmetry for the field $\varphi_{s \ell m}$.

Finally, since Eq.~\eqref{eq:asympt_decay_expr} was inferred from numerical
evolutions with $\ell = |s|$, it is worth checking to see if it holds even for
$\ell > |s|$.
Table~\ref{tab:decay_rates_lgs} shows the numerically computed asymptotic decay
rates for CT-symmetric initial data of types B and C, for $\ell = |s| + 1$.
Also shown are the predictions of Eq.~\eqref{eq:asympt_decay_expr} in
parentheses alongside each numerical value.
It is clear that Eq.~\eqref{eq:asympt_decay_expr} provides an excellent
approximation to the numerical decay rates at the two boundaries.

\begin{table}[t]
	\caption{Local power index $p$
		for $s \in \{\pm 1, \pm 2\}$ and $\ell = |s|+1$, evaluated at $\rho = \pm 1$, and $\tau/M = 1200$, for CT-symmetric initial data of types B and C.
		Also shown, in parentheses
		alongside each value, are the predictions of
		Eq.~\eqref{eq:asympt_decay_expr}, with which the numerical results are
		in excellent agreement.}
	\label{tab:decay_rates_lgs}
	\begin{ruledtabular}
		\begin{tabular}{lcccc}
			& \multicolumn{2}{c}{Type B} & \multicolumn{2}{c}{Type C} \\
			\cline{2-3} \cline{4-5}
			$s$ & $\horp$ & $\scrip$ & $\horp$ & $\scrip$ \\
			\hline
			$-1$ & $-2.989\,(-3)$ & $-4.996\,(-5)$ & $-1.981\,(-2)$ & $-3.990\,(-4)$ \\
			$+1$ & $-4.996\,(-5)$ & $-2.989\,(-3)$ & $-3.990\,(-4)$ & $-1.981\,(-2)$ \\
			$-2$ & $-2.986\,(-3)$ & $-6.996\,(-7)$ & $-1.976\,(-2)$ & $-5.975\,(-6)$ \\
			$+2$ & $-6.998\,(-7)$ & $-2.986\,(-3)$ & $-5.975\,(-6)$ & $-1.976\,(-2)$ \\
		\end{tabular}
	\end{ruledtabular}
\end{table}

\subsection{\NP{} and Aretakis charges} \label{sec:results:charges}

We now present calculations of the \NP{} and Aretakis charges ${}_s
N_{\ell m}$ and ${}_s A_{\ell m}$, using the definitions
\eqref{eq:NP_charge_Fplus} and \eqref{eq:Aretakis_charge_Fminus}, respectively.
We switch to a wider initial Gaussian with $\sigma = 0.3$;
see~Eq.~\eqref{eq:ic_num}. This is done to avoid numerical ill-conditioning in
the derivatives that enter the definitions of the charges, as discussed in
Sec.~\ref{sec:num_methods:charges}.

\begin{figure}[b]
	\includegraphics{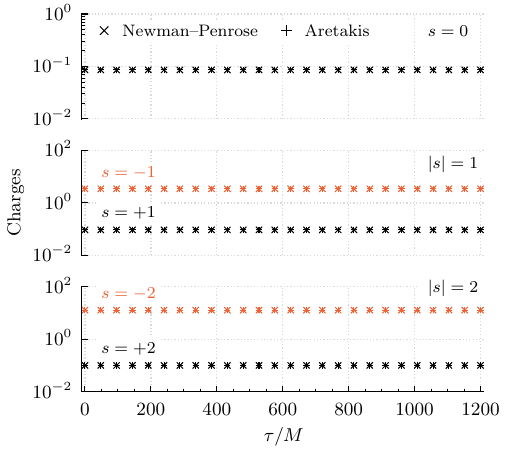}
    \caption{
        The \NP{} and Aretakis charges calculated from fields evolved using
        CT-symmetric initial data with noncompact support at $\horp$ and
        $\scrip$. We show the values of each charge (as indicated in the legend
        in the top panel) for: $s=0$ (top panel), $|s|=1$ (middle panel), and
        $|s|=2$ (bottom panel). Both charges are conserved according to
        Eqs.~\eqref{eq:np_cons} and~\eqref{eq:ar_cons}, and for a given value
        of $s$, agree with each other, in accordance with the matching
        relation~\eqref{eq:NP_Aretakis_matching_hyp}.
    }
	\label{fig:cts_arnp_0p3}
\end{figure}

In Fig.~\ref{fig:cts_arnp_0p3}, we show the \NP{} and Aretakis charges
computed from the fields $\varphi_{s \ell m}$ evolved from CT-symmetric initial
data for $s=0$ (top panel), $|s|=1$ (middle panel), and $|s|=2$ (bottom panel).
In all cases, the charges are conserved as expected from the
conservation laws~\eqref{eq:np_cons} and~\eqref{eq:ar_cons}, and, for a given
value of $s$, coincide with each other according to the matching
relation~\eqref{eq:NP_Aretakis_matching_hyp}.

\begin{figure}[t]
	\includegraphics{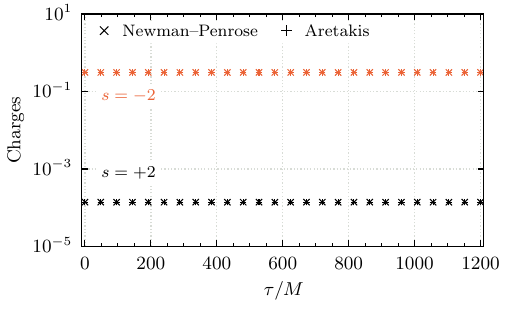}
    \caption{
        The \NP{} and Aretakis charges calculated from fields evolved using
        non-CT-symmetric initial data with noncompact support at $\horp$ and
        $\scrip$.
        We consider two different locations for the peak of the
        initial Gaussian, $ \rho_0 = \pm 0.5$. The charges are conserved, but
        now they no longer coincide for a given value of the spin $s$, because
        of the non-CT-symmetric initial data. Yet, the CT symmetry is
        manifest through the interchange ${}_s N_{\ell m} \leftrightarrow {}_s
        A_{\ell m}$ upon swapping the sign of $\rho_0$. This can be seen by
        looking at the data on the upper (lower) part of the figure that shows
        the \NP{} and Aretakis charges calculated for $s = -2$ ($s=+2$), computed using initial data with $\rho_0 = +0.5$ and $\rho_0 = -0.5$, respectively.
    }
    \label{fig:noncts_arnp_0p3}
\end{figure}

What happens if the initial data is not CT symmetric? We investigate this
question in Fig.~\ref{fig:noncts_arnp_0p3}, which shows the charges
${}_sN_{\ell m}$ and ${}_sA_{\ell m}$ for $s = \pm 2$, computed from fields
evolved from Gaussian initial data centered at $\rho_0 = \pm 0.5$.
The charges are still conserved according to Eqs.~\eqref{eq:np_cons}
and~\eqref{eq:ar_cons}, but now, because of the non-CT-symmetric initial
condition, they no longer coincide for a given value of the spin $s$. There
still exists, however, a manifestation of the CT symmetry, since the two
initial data are related by a reflection across the origin of the
Gaussian peak:
the two charges are \textit{interchanged} as,
\begin{equation}\label{eq:non_ct_sym_exchange}
	\sw N_{\ell m}(+\rho_0) \leftrightarrow \sw A_{\ell m}(-\rho_0), \qquad \rho_0 \neq 0.
\end{equation}
For example, the markers in the upper (lower) part of Fig.~\ref{fig:noncts_arnp_0p3} are the \NP{} and
Aretakis charges for $s = -2$ ($s = +2$), computed using initial data with $\rho_0 = +0.5$
and $\rho_0 = -0.5$, respectively.
The charges agree with one another within
their ``CT-symmetry pair'', as given by Eq.~\eqref{eq:non_ct_sym_exchange}.
We obtained the same results for all other combinations of $|s| \in \{0, 1, 2\}$, and $\rho_0 = \pm 0.5$.

Finally, we remark that the last terms in the expressions for the \NP{} and
Aretakis charges, given by Eqs.~\eqref{eq:NP_charge_Fplus}
and~\eqref{eq:Aretakis_charge_Fminus}, respectively, vanish identically when
$\ell = |s|$, regardless of the sign of $s$. That is, for $\ell = |s|$,
\begin{equation}
	\begin{split}
		s &= -|s| \implies \ell + s = 0,\\
		s &= +|s| \implies n_{\ell s} - 1 = -1 \implies F^{\pm,\,(n_{\ell s}-1)}_{s\ell m} = 0.
	\end{split}
\end{equation}
Hence, our discussion so far has not tested the contribution of these
terms to the conservation laws~\eqref{eq:np_cons} and~\eqref{eq:ar_cons},
or to the equivalence relation~\eqref{eq:NP_Aretakis_matching_hyp}.
In Appendix~\ref{app:ar_np_lgs}, we verify that these relations continue to
hold for $\ell > |s|$, in particular for $\ell = |s| + 1$.

\section{Conclusions} \label{sec:conclusions}

We studied the CT inversion of the extremal \RN{} spacetime: a discrete
conformal isometry that maps the two null surfaces $\horp$ and $\scrip$ onto
each other. We made this horizon--infinity duality manifest by constructing a
hyperboloidal formulation of the perturbations of this spacetime, with $\horp$
and $\scrip$ forming the two boundaries of a single compact domain. In this
formulation, the CT inversion becomes a spatial reflection combined with a
spin-weight reversal, as shown in Eq.~\eqref{eq:CT_action}. Our evolution
system, Eq.~\eqref{eq:regular_phi_direct}, describes scalar, electromagnetic,
and gravitational perturbations in a unified form, with constrained
electromagnetic dynamics for the gravitational sector; it is a reformulation of
the system presented by Agrawal et~al.~\cite{Agrawal:2025fsv} in terms of
CT-symmetry adapted hyperboloidal foliations.

Using this formulation, we studied the duality at several levels. First,
we numerically confirmed the CT action on the fields, as given by
Eqs.~\eqref{eq:CT_action_phi}--\eqref{eq:CT_action_psi}; see
Figs.~\ref{fig:ctsym_fields_spm2} and~\ref{fig:ctsym_fields_s0andpm1}.
We also confirmed the duality at the level of the late-time power-law tail
decay rates, as shown in Figs.~\ref{fig:lpi_s0_ver} and \ref{fig:lpi_s12} and
the corresponding Tables~\ref{tab:decay_rates_s0} and
\ref{tab:decay_rates_s12}.
For the decay rates at $\horp$ and $\scrip$ in particular, we inferred from our
numerical results a closed-form expression, Eq.~\eqref{eq:asympt_decay_expr},
which we expect to hold for all $\ell \geqslant |s|$.
Finally, we demonstrated the matching of the towers of conserved charges on
$\horp$ and $\scrip$, known as the Aretakis and \NP{} charges, respectively,
using our hyperboloidal formulation. We established this matching both
analytically, with Eq.~\eqref{eq:NP_Aretakis_matching_hyp} as the key result,
and numerically, by showing that the two sets of charges agree for a field
evolved from CT-symmetric initial data, as shown in
Fig.~\ref{fig:cts_arnp_0p3}.

Our manifestly CT-symmetric hyperboloidal framework opens various avenues for
future work. Here are some.
First, one could analyze the quasinormal-frequency content of the ringdown and
compare the extracted frequencies against frequency-domain
studies~\cite{Onozawa:1995vu,Andersson:1996xw,Richartz:2015saa,PanossoMacedo:2018hab}.
One could also explore the existence of a relation between the quasinormal-mode
amplitudes and the \NP{} and Aretakis charges. If such a relation exists, one could entertain
the idea of extracting the charges in a hypothetical black-hole spectroscopy analysis of an extremal \RN{} black hole.
Second, it would be important to study the precise late-time asymptotics
predictions of Angelopoulos et~al.~\cite{Angelopoulos:2018uwb}, going beyond a
local-power-index analysis only as done here, and to consider other types of
initial data. Conversely, it would be interesting to derive analytically our
predicted result for the local power index, Eq.~\eqref{eq:asympt_decay_expr},
of the wave equation of Agrawal et~al.~\cite{Agrawal:2025fsv}.
Third, one could study the fully coupled Einstein--Maxwell perturbations using
either Moncrief's gauge-invariant master variables or the coupled Teukolsky
system. This would allow us to examine how gravito-electromagnetic mode mixing
affects the Exton-–Newman–Penrose~\cite{Exton:1969im} and Aretakis charges, and
their late-time tails at both boundaries.
Fourth, our framework could serve as a basis for carrying out a fully
nonlinear study of the Aretakis instability, complementing the analysis of
Refs.~\cite{Lucietti:2012sf}; see also Ref.~\cite{Alvares:2025pbi} in this
connection.
Finally, our geometric construction could be generalized to the extremal Kerr
case, where the CT-symmetry holds for axially symmetric massless scalar field
perturbations~\cite{Bizon:2012we}.
In summary, there is much to be done.

\section*{Acknowledgments}

A.Z. is supported by NSF Grant No.~2309084.
H.O.S. thanks the organizing committee and the participants of the workshop
``Extremal Black Holes and the Third Law of Black Hole Thermodynamics'' held at
the Institute for Computational and Experimental Research in Mathematics
(ICERM), Brown University, which triggered his interest in extremal black
holes.

\appendix

\section{Numerical diagnostics} \label{app:num_diag}

In this Appendix, we present several tests that we performed
to validate our numerical code.

\begin{figure}[b]
	\includegraphics{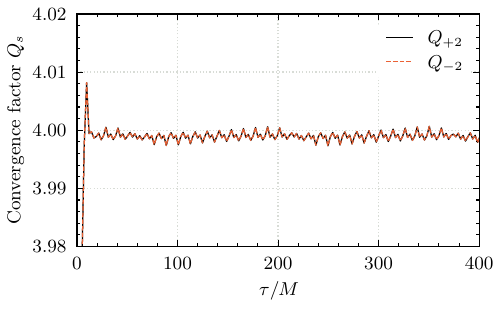}
	\caption{
    The convergence factor $Q_{s}$ for $s = +2$ (solid line) and $s = -2$
    (dashed line) with the spatial step size held fixed at the production value $\dd
    y = 10^{-4}$, while the temporal step size is successively halved
    starting from the coarse value $\dd \tau_0 = 0.24M$ i.e., $\dd \tau = \dd
    \tau_0/2^k$.
    The convergence factor settles to approximately $4$, consistent with our
    use of the H4 time integrator.
    }
	\label{fig:rich_conv_s2_dxfixed}
\end{figure}

\begin{figure}[b]
	\includegraphics{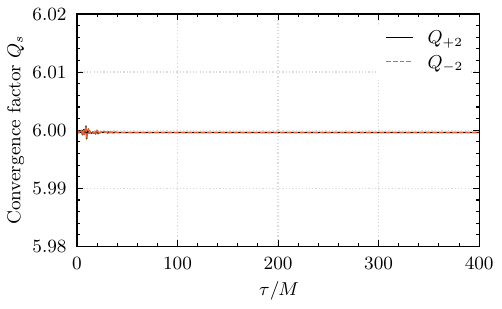}
	\caption{
        The convergence factor $Q_{s}$ for $s = +2$ (solid line) and $s = -2$
        (dashed line) with the temporal step size held fixed at the production value $\dd
        \tau = 0.06M$,
       	while the spatial step size is successively halved starting
        from the coarse value $\dd y_0 = 4 \times 10^{-4}$ i.e., $\dd y = \dd
        y_0/2^k$. The convergence factor settles to the approximate value of 6,
        consistent with our use of sixth-order spatial finite differences.
    }
	\label{fig:rich_conv_s2_dtfixed}
\end{figure}

\subsection{Convergence tests}

We perform a three-level Richardson convergence analysis to check the validity
of our code. Given a function $f(\tau, \rho)$, the $L^2$-norm, over either a
spatial or temporal domain $D$, is defined as
\begin{equation}
	\lVert f \rVert_{2} = \left( \frac{1}{\lvert D \rvert}
    \int_{D} \, \lvert f \rvert^2 \, \dd \mu \right)^{1/2},
\end{equation}
while the $L^1$-norm is defined as
\begin{equation}
	\lVert f \rVert_{1} = \frac{1}{\lvert D \rvert}
    \int_{D} \, \lvert f \rvert \, \dd \mu .
\end{equation}

We evolved the system \eqref{eq:firstorder_bothspace_time} using CT-symmetric
initial data \eqref{eq:ic_num}, with $\sigma = 0.1$. We present our analysis
for $s = \pm 2$; we found similar results for $s = 0$ and $\pm 1$. We
considered $\ell = |s|$ only.

First, we consider the case where the spatial step size is held fixed at the
production value $\dd y = 10^{-4}$, while the temporal step size is
successively halved starting from the value $\dd \tau_0 = 0.24M$.
That is, we consider $\dd \tau = \dd \tau_0/2^k$, where $k = \{0,1,2\}$,
denoting the three cases as ``coarse'', ``mid'' (for ``medium''), and ``fine''
resolutions, respectively.

We define the convergence factor $Q_s$
\begin{equation}\label{eq:Q_defn}
	Q_s(\tau) = \log_2
    \frac{\|\varphi^{\text{coarse}} - \varphi^{\text{mid}}\|_{2}}{\|\varphi^{\text{mid}} - \varphi^{\text{fine}}\|_{2}},
\end{equation}
where the $L^2$-norm is taken over the spatial domain.
We drop the subscript $s
\ell m$ and the $(\tau, \rho)$ dependence on the right hand side of
Eq.~\eqref{eq:Q_defn} to lighten the notation.
However, we keep the spin label $s$ on the left hand side of
Eq.~\eqref{eq:Q_defn}, because it will be relevant to our discussion.

Figure~\ref{fig:rich_conv_s2_dxfixed} shows $Q_{\pm 2}$ which clearly
exhibits fourth order convergence, as expected from our use of the H4 time
integrator. The two curves $Q_{\pm 2}$ overlap
perfectly; this is not a coincidence, but rather, a manifestation of the
CT-symmetry.

Next, we consider the opposite case where the temporal step size is now held
fixed at the production value $\dd \tau = 0.06M$, while the spatial size is
successively halved starting from the coarse value $\dd y_0 = 4 \times
10^{-4}$. Once again, the three cases are denoted as ``coarse'', ``mid'', and
``fine'', respectively.
Figure~\ref{fig:rich_conv_s2_dtfixed} shows $Q_{\pm 2}$ for this case,
which clearly exhibits sixth order convergence, consistent with our use of
sixth-order finite difference stencils.

\subsection{Field residuals}

Since our discretization is CT-symmetric by construction, the following
residual is expected to converge to zero assuming CT-symmetric initial data:
\begin{equation}\label{eq:ctsym_resid}
	\mathcal{E}^{(\varphi)}_{s\ell m}(\tau,\rho) =\varphi_{-s,\ell m}(\tau,\rho)    -\varphi_{s \ell m}(\tau,-\rho).
\end{equation}

For non-CT-symmetric initial data, i.e., Eq.~\eqref{eq:ic_num} with $\rho_0
\neq 0$, we must use the following expression instead:
\begin{align}\label{eq:nonctsym_resid}
    \begin{split}
        \bar{\mathcal{E}}^{(\varphi)}_{s\ell m}(\tau,\rho; \rho_0)
        &=
        \varphi_{-s,\ell m}(\tau,\rho; -\rho_0)
        \\
        &\quad \, -
        \varphi_{s \ell m}(\tau,-\rho; \rho_0).
    \end{split}
\end{align}

Taken together, the residual expressions~\eqref{eq:ctsym_resid}
and~\eqref{eq:nonctsym_resid} provide another  numerical diagnostic of the CT
symmetry in our code.
We investigated these expressions using fields evolved from the initial
data~\eqref{eq:ic_num} with $\sigma = 0.1$, setting the step sizes to the
production values $\dd y = 10^{-4}$ and $\dd \tau = 0.06M$.
We plot the results for a fixed value of $\rho = \rho_e = 1$, since $\pm
\rho_e$ represent $\scrip$ and $\horp$.

\begin{figure}[t]
    \includegraphics[width=\columnwidth]{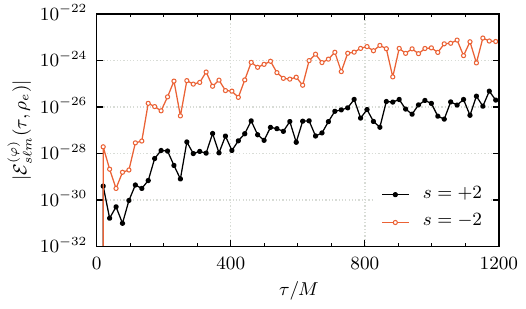}
	\caption{
        The residual $|\mathcal{E}^{(\varphi)}_{s\ell m}(\tau,\rho_e)|$, given
        by Eq.~\eqref{eq:ctsym_resid}, where $\rho_e = 1$, for the spin values
        $s = +2$ and $s = -2$. The residuals are round-off dominated for the
        entire evolution.
    }
	\label{fig:phi_resid_ctsym}
\end{figure}

\begin{figure}[t]
    \includegraphics[width=\columnwidth]{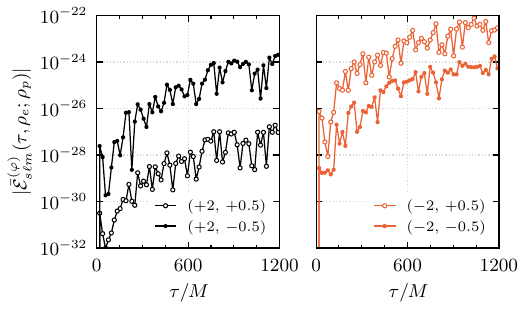}
    \caption{
      The residuals $|\bar{\mathcal{E}}^{(\varphi)}_{s\ell
      m}(\tau,\rho_e;\rho_0)|$, given by Eq.~\eqref{eq:nonctsym_resid}, where
      $\rho_e = 1$, for $s = +2$ (left panel) and $s = -2$ (right panel), with
      initial peak locations $\rho_0 = 0.5$ (open circles) and $\rho_0 = -0.5$
      (solid circles). As in Fig.~\ref{fig:phi_resid_ctsym}, the residuals are
      round-off dominated for the entire evolution.
    }
    \label{fig:phi_resid_nonctsym}
\end{figure}

Figure~\ref{fig:phi_resid_ctsym} shows $| \mathcal{E}^{(\varphi)}_{s\ell
m}(\tau,\rho_e)|$ for the spin-weight values $s = \pm 2$. We see that the residuals
are round-off error dominated for the entire evolution.
Similarly, Figure~\ref{fig:phi_resid_nonctsym} shows
$|\bar{\mathcal{E}}^{(\varphi)}_{s\ell m}(\tau,\rho_e; \rho_0)|$ for the spin
values $s = \pm 2$ and the peak location values $\rho_0 = \pm 1/2$.
Again, the residuals are round-off error dominated for the full evolution.

\subsection{Energy balance}

Equations~\eqref{eq:E_from_e} and~\eqref{eq:E_from_js} provide two expressions
for the normalized energy, both obtained from the same energy balance
expression~\eqref{eq:ebal_eqn}:
\begin{equation}\label{eq:En_diag}
	E_n(\tau) = \frac{1}{E(0)} \int_{-1}^{1} e(\tau,\rho) \, \dd \rho,
\end{equation}
and
\begin{equation}\label{eq:Eb_diag}
	E_b(\tau) = 1 -\frac{1}{E(0)} \int_{0}^{\tau} \mathcal{F}(\xi) \, \dd \xi.
\end{equation}
As a result, analytically, the difference $|E_n(\tau) - E_b(\tau)| $ is
expected to be identically zero. Numerically, we expect the difference to
converge to zero at the order of the numerical scheme, thereby providing a
diagnostic for our code. We remind the reader of the CT-symmetric nature of
$E(\tau)$, as a result of which it is sufficient to consider
Eqs.~\eqref{eq:En_diag} and \eqref{eq:Eb_diag} for a single sign of the spin
$s$, assuming that the initial data is CT-symmetric.

\begin{table}[t]
	\caption{
		The $L^2$ and $L^1$-norms of $E_n(\tau) - E_b(\tau)$ for $s = -2$,
		calculated at a fixed spatial step size $\dd y = 10^{-4}$, with
		successively halved temporal steps $\dd \tau = \dd \tau_0/2^k$, where
		$\dd \tau_0 = 0.48M$ and $k = \{0,\ldots,3\}$. The successive error
		ratios approach $2^4$, which is consistent with the fourth-order accuracy of the
		H4 time integrator.
	}
	\begin{ruledtabular}
		\begin{tabular}{c c c c c}
			$k$
			& $\|E_n(\tau) - E_b(\tau)\|_{2}$ & Ratio
			& $\|E_n(\tau) - E_b(\tau)\|_{1}$ & Ratio \\
			\hline
			$0$ & $\num{4.065229738397202}$ & $-$ & $\num{3.5684765127125746}$ & $-$ \\
			$1$ & $\num{0.021727708865970443}$ & $\num{187.09886824579527}$ & $\num{0.007897426479976558}$ & $\num{451.8530842623517}$ \\
			$2$ & $\num{0.0012194344341586532}$ & $\num{17.81785740777563}$ & $\num{0.00043934696792642994}$ & $\num{17.975374946252064}$ \\
			$3$ & $\num{7.436947115465764e-05}$ & $\num{16.39697600676406}$ & $\num{2.7539845724352917e-05}$ & $\num{15.953138311807045}$
		\end{tabular}
	\end{ruledtabular}
	\label{tab:ctsym_ebal_conv_l2_l1}
\end{table}

We now present the results of this diagnostic on our code. We evolve the system
using a CT symmetric initial condition with $\sigma = 0.1$, and present our
results for spin values $s = \pm 2$; similar results hold for other spin values
as well.
This diagnostic is numerically challenging because of the quadrature errors arising
from the integrals in Eqs.~\eqref{eq:E_from_e} and \eqref{eq:E_from_js},
particularly the time integral in the latter. To mitigate this issue, we evolve
the system for short periods of time ($\tau \approx 20M$), and store the data on
\textit{every} time slice~\cite{Zenginoglu:2026bwc}.  We use Simpson quadrature
to perform all the necessary integrals.

\begin{figure}[t]
	\includegraphics{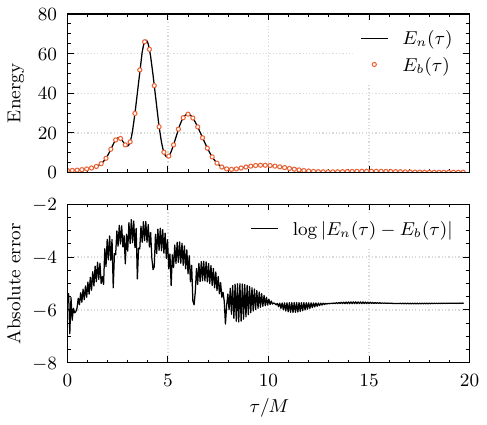}
	\caption{
        Energy balance analysis.
        In the top panel we show the normalized energies $E_n(\tau)$ and $E_b(\tau)$
        for $s = -2$, evolved from CT-symmetric initial data with
        $\sigma = 0.1$, with the spatial and temporal step sizes set to the
        production values $\dd y = 10^{-4}$ and $\dd \tau = 0.06M$.
        In the bottom panel we show the logarithm of the absolute error $|E_n(\tau) -
        E_b(\tau)|$ for the same parameters. The absolute errow decreases to below
        $10^{-5}$ by $\tau \approx 8M$.
    }
	\label{fig:ebal_ctsym}
\end{figure}

Table~\ref{tab:ctsym_ebal_conv_l2_l1} shows both
$\|E_n(\tau)-E_b(\tau)\|_2$ and $\|E_n(\tau)-E_b(\tau)\|_1$,
where we fix the spatial step-size to the production value $\dd y =
10^{-4}$, while successively halving the temporal step size, starting from $\dd
\tau_0 = 0.48M$. The norms are taken over the temporal domain. In both cases,
the successive error ratios approach $2^4$, consistent with the fourth-order
accuracy of the H4 time integrator.

In addition, in Fig.~\ref{fig:ebal_ctsym}, we show $E_n(\tau)$, $E_b(\tau)$,
and the logarithm of the absolute error $|E_n(\tau) - E_b(\tau)|$ for the production run
parameters $\dd y = 10^{-4}$ and $\dd \tau = 0.06M$, which correspond to $k = 3$ in Table~\ref{tab:ctsym_ebal_conv_l2_l1}.
We see that the error drops below $10^{-5}$ by $\tau \approx 8M$.

\section{Eliminating time derivatives from the definitions of \(F_{s \ell m}^{\pm,\,(n)}\)}
\label{app:elim_td}

In this Appendix, we introduce a recursion relation that allows us to compute
the Aretakis and \NP{} charges at constant-$\tau$ surfaces.
To lighten the notation, we suppress the subscripts $\ell m$ herein.

We start by noting that the definitions~\eqref{eq:Fplus_exp_full}
and~\eqref{eq:Fminus_exp_full} for the quantities $F_s^{\pm,\,(n)}$ can be
written compactly as,
\begin{equation}\label{eq:Fplus_minus_compact}
	F_{s}^{\pm,\,(n)} = \frac{1}{n!} \left. (L_{\pm}^n \, {\tilde{\varphi}}_{\pm})\right|_{\rho = \pm 1},
\end{equation}
where we defined
\begin{subequations}
    \begin{align}
            \tilde{\varphi}_{\pm} &= \tfrac{1}{2}(1\pm\rho)\varphi_{\pm s},
            \label{eq:def_phi_tilde}
            \\[.2em]
            L_{\pm} &= \mathcal{A}_{\pm}(\rho)\partial_{\rho} + \mathcal{B}(\rho)\partial_{\tau},
            \label{eq:def_Lpm}
    \end{align}
and,
\begin{equation}
    \mathcal{A}_{\pm}(\rho) = \mp (1\pm \rho)^2 / 2,
    \quad
    \mathcal{B}(\rho) = - 4M/(1+\rho^2).
\end{equation}
\end{subequations}
We adopt the notation $L_{\pm}^n$ to indicate the operator $L_{\pm}$ applied $n$ times in succession.

By further defining ${}_s\Phi_k$ as the $k$-th partial derivative of the field $\varphi_s$
with respect to $\tau$,
\begin{equation}\label{eq:Phik_defn}
	{}_s\Phi_k = \partial_{\tau}^k \varphi_s,
\end{equation}
we write the regular compactified wave equation \eqref{eq:regular_phi_direct} in the following recursive form:
\begin{subequations} \label{eq:Phi_k_eqn}
    \begin{align}
    	{}_s\Phi_0 &= \varphi_s,
        \\
        {}_s\Phi_1 &= \pi_s,\\
        \begin{split}
            {}_s\Phi_k &= [ b(\rho)\partial_{\rho}^2 - d_s(\rho)\partial_{\rho}- V_s(\rho) ] \, {}_s\Phi_{k-2}
            \\
                   &\quad - [ a(\rho)\partial_{\rho} + g_s(\rho) ] \, {}_s\Phi_{k-1},
                   \quad \textrm{for} \quad k \geqslant 2.
        \end{split}
    \end{align}
\end{subequations}
The explicit forms of $a$, \dots, $V_s$ are given in Eq.~\eqref{eq:def_a_to_V}.
We remark that the base cases ${}_s\Phi_0$ and ${}_s\Phi_1$ are already available
from our evolution code; see~Eqs.~\eqref{eq:pi_psi_defn} and~\eqref{eq:firstorder_bothspace_time}.

Next, we define the quantity
\begin{equation}\label{eq:Gk_defn}
	G_{k}^{\pm,\,(j)} = \partial_{\tau}^k(L_{\pm}^j \, \tilde{\varphi}_{\pm}), \quad j \geqslant 0,
\end{equation}
which depends implicitly on $s$ through $\tilde{\varphi}_{\pm}$.
Comparing Eqs.~\eqref{eq:Fplus_minus_compact} and \eqref{eq:Gk_defn}, we find:
\begin{equation}\label{eq:Gk_relation_Fpm}
	F_s^{\pm,\,(n)} =
    \left. \frac{1}{n!}G_{0}^{\pm,\,(n)} \right|_{\rho = \pm 1}
    = \left. \frac{1}{n!}(L_{\pm}^n \, \tilde{\varphi}_{\pm}) \right|_{\rho = \pm 1}.
\end{equation}
The time derivatives appearing in Eq.~\eqref{eq:Gk_defn} can be eliminated by
means of a recurrence relation for $G_{k}^{\pm, \, (j)}$ which involves only spatial
derivatives, and for which ${}_s\Phi_k$, as defined in Eq.~\eqref{eq:Phi_k_eqn},
naturally serves as the base case. Combined with
Eq.~\eqref{eq:Gk_relation_Fpm}, this recurrence relation thus allows us to
compute $F_s^{\pm, \, (n)}$ on surfaces of constant-$\tau$.

We now derive the recurrence relation for $G_{k}^{\pm,\,(j)}$.
The base case is obtained by combining the definitions of
$\tilde{\varphi}_{\pm}$ and ${}_s\Phi_k$ from Eqs.~\eqref{eq:def_phi_tilde}
and~\eqref{eq:Phik_defn}, respectively:
\begin{equation}\label{eq:Gk_m_rec_bc}
	G_{k}^{\pm,\,(0)}
    = \partial_{\tau}^k \tilde{\varphi}_{\pm}
    = \tfrac{1}{2}(1\pm \rho)\,{}_{\pm s}\Phi_k,
\end{equation}
while the recursive case is obtained from the definitions of $L_{\pm}$ and
$G_{k}^{\pm,\,(j)}$ from Eqs.~\eqref{eq:def_Lpm} and~\eqref{eq:Gk_defn},
respectively:
\begin{align}\label{eq:Gk_m_rec}
		G_{k}^{\pm,\,(j)} &= \partial_{\tau}^k \left[L_{\pm} \, (L_{\pm}^{j-1}\tilde{\varphi}_{\pm}) \right]
        \nonumber \\[.2em]
		&= \mathcal{A}_{\pm}(\rho) \, \partial_{\rho} \, \partial_{\tau}^k (L_{\pm}^{j-1}\tilde{\varphi}_{\pm}) + \mathcal{B}(\rho) \, \partial_{\tau}^{k+1} (L_{\pm}^{j-1}\tilde{\varphi}_{\pm})
        \nonumber \\[.4em]
		&= \mathcal{A}_{\pm}(\rho) \, \partial_{\rho} (G_{k}^{\pm,\,(j-1)}) + \mathcal{B}(\rho) \, G_{k+1}^{\pm,\,(j-1)}.
\end{align}
Thus, $G_{0}^{\pm,\,(n)}$ can be computed using the recurrence
relation~\eqref{eq:Gk_m_rec} together with the base
case~\eqref{eq:Gk_m_rec_bc}, which is itself determined recursively via
Eq.~\eqref{eq:Phi_k_eqn} for ${}_s\Phi_k$.

\section{\NP{} and Aretakis charges for $\ell > |s|$} \label{app:ar_np_lgs}

\begin{figure}[t]
	\includegraphics{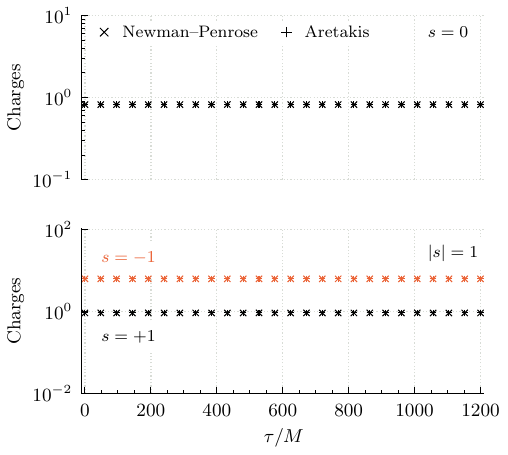}
	\caption{The \NP{} and Aretakis charges calculated from fields evolved using
		CT-symmetric initial data with noncompact support at $\horp$ and
		$\scrip$, now with $\ell = |s| + 1$.
		We show the values of each charge (as indicated in the legend
		in the top panel) for $s=0$ (top panel) and $|s|=1$ (bottom panel).
		As in the case where $\ell = |s|$, shown in Fig.~\ref{fig:cts_arnp_0p3},
		both charges are conserved, consistent with
		Eqs.~\eqref{eq:np_cons} and~\eqref{eq:ar_cons}, and are equivalent,
		in agreement with Eq.~\eqref{eq:NP_Aretakis_matching_hyp}.
	}
	\label{fig:cts_arnp_0p3_lsp1}
\end{figure}

As discussed in Sec.~\ref{sec:results:charges}, the last terms in the
expressions for the \NP{} and Aretakis charges,
given by Eqs.~\eqref{eq:NP_charge_Fplus} and~\eqref{eq:Aretakis_charge_Fminus}, respectively,
vanish identically when $\ell = |s|$.
It is therefore of interest to verify the equivalence
relation~\eqref{eq:NP_Aretakis_matching_hyp}, as well as the conservation
laws~\eqref{eq:np_cons} and~\eqref{eq:ar_cons}, for $\ell > |s|$.
In Fig.~\ref{fig:cts_arnp_0p3_lsp1}, we show the \NP{} and Aretakis charges
computed from the fields $\varphi_{s\ell m}$ evolved from CT-symmetric initial
data for $s = 0$ (top panel) and $|s| = 1$ (bottom panel), for
$\ell = |s| + 1$.
We do not compute the charges for $|s| = 2$ here, as the calculation
becomes ill-conditioned owing to the larger number of derivatives
involved compared with the earlier $\ell = |s|$ case.
We see that the conservation laws~\eqref{eq:np_cons} and~\eqref{eq:ar_cons},
as well as the equivalence relation~\eqref{eq:NP_Aretakis_matching_hyp}, continue to hold in this case.

\bibliography{biblio}

@article{Onozawa:1995vu,
	author = "Onozawa, Hisashi and Mishima, Takashi and Okamura, Takashi and Ishihara, Hideki",
	title = "{Quasinormal modes of maximally charged black holes}",
	eprint = "gr-qc/9603021",
	archivePrefix = "arXiv",
	reportNumber = "TIT-HEP-311, COSMO-61",
	doi = "10.1103/PhysRevD.53.7033",
	journal = "Phys. Rev. D",
	volume = "53",
	pages = "7033--7040",
	year = "1996"
}

@article{PanossoMacedo:2018hab,
	author = "Panosso Macedo, Rodrigo and Jaramillo, Jos{\'e} Luis and Ansorg, Marcus",
	title = {{Hyperboloidal slicing approach to quasi-normal mode expansions: the Reissner-Nordstr{\"o}m case}},
	eprint = "1809.02837",
	archivePrefix = "arXiv",
	primaryClass = "gr-qc",
	doi = "10.1103/PhysRevD.98.124005",
	journal = "Phys. Rev. D",
	volume = "98",
	number = "12",
	pages = "124005",
	year = "2018"
}

@article{Alvares:2025pbi,
	author = "{\'A}lvares, Jo{\~a}o D. and Va{\~n}{\'o}-Vi{\~n}uales, Alex",
	title = "{Charged scalar field at future null infinity via nonlinear hyperboloidal evolution}",
	eprint = "2506.15311",
	archivePrefix = "arXiv",
	primaryClass = "gr-qc",
	doi = "10.1103/w94x-d6j8",
	journal = "Phys. Rev. D",
	volume = "112",
	number = "10",
	pages = "104053",
	year = "2025",
	note = "[Erratum: Phys.Rev.D 113, 049902 (2026)]"
}

@article{Andersson:1996xw,
	author = "Andersson, Nils and Onozawa, Hisashi",
	title = "{Quasinormal modes of nearly extreme Reissner-Nordstrom black holes}",
	eprint = "gr-qc/9607054",
	archivePrefix = "arXiv",
	reportNumber = "TIT-HEP-339, COSMO-76, WUGRAV-96-7",
	doi = "10.1103/PhysRevD.54.7470",
	journal = "Phys. Rev. D",
	volume = "54",
	pages = "7470--7475",
	year = "1996"
}

@article{Moncrief:1974gw,
	author = "Moncrief, Vincent",
	title = "{Odd-parity stability of a Reissner-Nordstr{\"o}m black hole}",
	doi = "10.1103/PhysRevD.9.2707",
	journal = "Phys. Rev. D",
	volume = "9",
	pages = "2707--2709",
	year = "1974"
}

@article{Moncrief:1974ng,
	author = "Moncrief, Vincent",
	title = "{Stability of Reissner-Nordstr{\"o}m black holes}",
	doi = "10.1103/PhysRevD.10.1057",
	journal = "Phys. Rev. D",
	volume = "10",
	pages = "1057--1059",
	year = "1974"
}

@article{Bizon:2016flx,
	author = "Bizo{\'n}, Piotr and Kahl, Michal",
	title = {{A Yang{\textendash}Mills field on the extremal Reissner{\textendash}Nordstr{\"o}m black hole}},
	eprint = "1603.04795",
	archivePrefix = "arXiv",
	primaryClass = "gr-qc",
	doi = "10.1088/0264-9381/33/17/175013",
	journal = "Class. Quant. Grav.",
	volume = "33",
	number = "17",
	pages = "175013",
	year = "2016"
}

@article{Moncrief:1975sb,
	author = "Moncrief, Vincent",
	title = "{Gauge-invariant perturbations of Reissner-Nordstr{\"o}m black holes}",
	doi = "10.1103/PhysRevD.12.1526",
	journal = "Phys. Rev. D",
	volume = "12",
	pages = "1526--1537",
	year = "1975"
}

@article{Newman:1968uj,
    author = "Newman, E. T. and Penrose, R.",
    title = "{New conservation laws for zero rest-mass fields in asymptotically flat space-time}",
    doi = "10.1098/rspa.1968.0112",
    journal = "Proc. Roy. Soc. Lond. A",
    volume = "305",
    pages = "175--204",
    year = "1968"
}

@article{Newman:1965ik,
    author = "Newman, E. T. and Penrose, R.",
    title = "{10 exact gravitationally-conserved quantities}",
    doi = "10.1103/PhysRevLett.15.231",
    journal = "Phys. Rev. Lett.",
    volume = "15",
    pages = "231--233",
    year = "1965"
}

@article{Gelles:2025gxi,
	author = "Gelles, Zachary and Pretorius, Frans",
	title = "{Accumulation of charge on an extremal black hole{\textquoteright}s event horizon}",
	eprint = "2503.04881",
	archivePrefix = "arXiv",
	primaryClass = "gr-qc",
	doi = "10.1103/m8zv-tnfm",
	journal = "Phys. Rev. D",
	volume = "112",
	number = "6",
	pages = "064003",
	year = "2025"
}

@article{Exton:1969im,
    author = "Exton, A. R. and Newman, E. T. and Penrose, R.",
    title = "{Conserved quantities in the Einstein-Maxwell theory}",
    doi = "10.1063/1.1665006",
    journal = "J. Math. Phys.",
    volume = "10",
    pages = "1566--1570",
    year = "1969"
}

@article{Aretakis:2011ha,
    author = "Aretakis, Stefanos",
    title = {{Stability and Instability of Extreme Reissner-Nordstr{\"o}m Black Hole Spacetimes for Linear Scalar Perturbations I}},
    eprint = "1110.2007",
    archivePrefix = "arXiv",
    primaryClass = "gr-qc",
    doi = "10.1007/s00220-011-1254-5",
    journal = "Commun. Math. Phys.",
    volume = "307",
    pages = "17--63",
    year = "2011"
}

@article{Aretakis:2011hc,
    author = "Aretakis, Stefanos",
    title = {{Stability and Instability of Extreme Reissner-Nordstr{\"o}m Black Hole Spacetimes for Linear Scalar Perturbations II}},
    eprint = "1110.2009",
    archivePrefix = "arXiv",
    primaryClass = "gr-qc",
    doi = "10.1007/s00023-011-0110-7",
    journal = "Annales Henri Poincare",
    volume = "12",
    pages = "1491--1538",
    year = "2011"
}

@article{Charalambous:2025hlc,
    author = "Charalambous, Panagiotis and Donnay, Laura and Lupsasca, Alexandru",
    title = "{Generalized Couch-Torrence inversions}",
    eprint = "2512.18664",
    archivePrefix = "arXiv",
    primaryClass = "gr-qc",
    doi = "10.1007/JHEP03(2026)239",
    journal = "JHEP",
    volume = "03",
    pages = "239",
    year = "2026"
}

@article{Akhond:2026suo,
    author = "Akhond, Mohammad and Bianchi, Massimo and Cristofaro, Antonio and Riccioni, Fabio",
    title = "{Couch-Torrence conformal inversion, supersymmetry and conserved charges for D3-branes}",
    eprint = "2604.27815",
    archivePrefix = "arXiv",
    primaryClass = "hep-th",
    doi = "10.21468/scipostphys.21.4.105",
    journal = "SciPost Phys.",
    volume = "21",
    number = "4",
    pages = "105",
    year = "2026"
}

@article{Godazgar:2018vmm,
	author = "Godazgar, Hadi and Godazgar, Mahdi and Pope, C. N.",
	title = "{Subleading BMS charges and fake news near null infinity}",
	eprint = "1809.09076",
	archivePrefix = "arXiv",
	primaryClass = "hep-th",
	doi = "10.1007/JHEP01(2019)143",
	journal = "JHEP",
	volume = "01",
	pages = "143",
	year = "2019"
}

@article{Godazgar:2018dvh,
	author = "Godazgar, Hadi and Godazgar, Mahdi and Pope, C. N.",
	title = "{Tower of subleading dual BMS charges}",
	eprint = "1812.06935",
	archivePrefix = "arXiv",
	primaryClass = "hep-th",
	doi = "10.1007/JHEP03(2019)057",
	journal = "JHEP",
	volume = "03",
	pages = "057",
	year = "2019"
}

@article{Godazgar:2018qpq,
	author = "Godazgar, Hadi and Godazgar, Mahdi and Pope, C. N.",
	title = "{New dual gravitational charges}",
	eprint = "1812.01641",
	archivePrefix = "arXiv",
	primaryClass = "hep-th",
	reportNumber = "MI-TH-1812",
	doi = "10.1103/PhysRevD.99.024013",
	journal = "Phys. Rev. D",
	volume = "99",
	number = "2",
	pages = "024013",
	year = "2019"
}

@article{Macaulay:2022opn,
	author = "Macaulay, George and Long, George",
	title = "{Linear Newman-Penrose charges as subleading BMS and dual BMS charges}",
	eprint = "2206.11097",
	archivePrefix = "arXiv",
	primaryClass = "gr-qc",
	doi = "10.1088/1402-4896/aca0cf",
	journal = "Phys. Scripta",
	volume = "97",
	number = "12",
	pages = "125209",
	year = "2022"
}

@article{Aretakis:2012ei,
    author = "Aretakis, Stefanos",
    title = "{Horizon Instability of Extremal Black Holes}",
    eprint = "1206.6598",
    archivePrefix = "arXiv",
    primaryClass = "gr-qc",
    doi = "10.4310/ATMP.2015.v19.n3.a1",
    journal = "Adv. Theor. Math. Phys.",
    volume = "19",
    pages = "507--530",
    year = "2015"
}

@article{Fernandes:2020jto,
    author = "Fernandes, Karan and Ghosh, Debodirna and Virmani, Amitabh",
    title = "{Horizon Hair from Inversion Symmetry}",
    eprint = "2008.04365",
    archivePrefix = "arXiv",
    primaryClass = "hep-th",
    doi = "10.1088/1361-6382/abd225",
    journal = "Class. Quant. Grav.",
    volume = "38",
    number = "5",
    pages = "055006",
    year = "2020"
}

@article{Lucietti:2012sf,
    author = "Lucietti, James and Reall, Harvey S.",
    title = "{Gravitational instability of an extreme Kerr black hole}",
    eprint = "1208.1437",
    archivePrefix = "arXiv",
    primaryClass = "gr-qc",
    doi = "10.1103/PhysRevD.86.104030",
    journal = "Phys. Rev. D",
    volume = "86",
    pages = "104030",
    year = "2012"
}

@article{Apetroaie:2022rew,
    author = "Apetroaie, Marios Antonios",
    title = {{Instability of Gravitational and Electromagnetic Perturbations of Extremal Reissner{\textendash}Nordstr{\"o}m Spacetime}},
    eprint = "2211.09182",
    archivePrefix = "arXiv",
    primaryClass = "gr-qc",
    doi = "10.1007/s40818-023-00158-5",
    journal = "Ann. PDE",
    volume = "9",
    number = "2",
    pages = "22",
    year = "2023"
}

@misc{Ori:2013iua,
    author = "Ori, Amos",
    title = "{Late-time tails in extremal Reissner-Nordstr{\"o}m spacetime}",
    eprint = "1305.1564",
    archivePrefix = "arXiv",
    primaryClass = "gr-qc",
    month = "5",
    year = "2013"
}

@article{Sela:2015vua,
    author = "Sela, Orr",
    title = "{Late-time decay of perturbations outside extremal charged black hole}",
    eprint = "1510.06169",
    archivePrefix = "arXiv",
    primaryClass = "gr-qc",
    doi = "10.1103/PhysRevD.93.024054",
    journal = "Phys. Rev. D",
    volume = "93",
    number = "2",
    pages = "024054",
    year = "2016"
}

@article{Sela:2016qau,
	author = "Sela, Orr",
	title = "{Late-time decay of coupled electromagnetic and gravitational perturbations outside an extremal charged black hole}",
	eprint = "1609.00397",
	archivePrefix = "arXiv",
	primaryClass = "gr-qc",
	doi = "10.1103/PhysRevD.94.084006",
	journal = "Phys. Rev. D",
	volume = "94",
	number = "8",
	pages = "084006",
	year = "2016"
}

@article{Godazgar:2017igz,
    author = "Godazgar, Hadi and Godazgar, Mahdi and Pope, C. N.",
    title = "{Aretakis Charges and Asymptotic Null Infinity}",
    eprint = "1707.09804",
    archivePrefix = "arXiv",
    primaryClass = "hep-th",
    reportNumber = "MI-TH-1761",
    doi = "10.1103/PhysRevD.96.084055",
    journal = "Phys. Rev. D",
    volume = "96",
    number = "8",
    pages = "084055",
    year = "2017"
}

@article{Cvetic:2018gss,
    author = "Cveti{\v{c}}, Mirjam and Satz, Alejandro",
    title = "{General relation between Aretakis charge and Newman-Penrose charge}",
    eprint = "1811.05627",
    archivePrefix = "arXiv",
    primaryClass = "hep-th",
    reportNumber = "UPR-1283-T",
    doi = "10.1103/PhysRevD.98.124035",
    journal = "Phys. Rev. D",
    volume = "98",
    number = "12",
    pages = "124035",
    year = "2018"
}

@article{Murata:2012ct,
	author = "Murata, Keiju",
	title = "{Instability of higher dimensional extreme black holes}",
	eprint = "1211.6903",
	archivePrefix = "arXiv",
	primaryClass = "gr-qc",
	doi = "10.1088/0264-9381/30/7/075002",
	journal = "Class. Quant. Grav.",
	volume = "30",
	pages = "075002",
	year = "2013"
}

@article{Blaksley:2007ak,
	author = "Blaksley, Carl J. and Burko, Lior M.",
	title = {{The Late-time tails in the Reissner-Nordstr{\"o}m spacetime revisited}},
	eprint = "0710.2915",
	archivePrefix = "arXiv",
	primaryClass = "gr-qc",
	doi = "10.1103/PhysRevD.76.104035",
	journal = "Phys. Rev. D",
	volume = "76",
	pages = "104035",
	year = "2007"
}

@article{Cvetic:2020zqb,
    author = "Cveti{\v{c}}, M. and Pope, C. N. and Saha, A. and Satz, A.",
    title = "{Gaussian Null Coordinates for Rotating Charged Black Holes and Conserved Charges}",
    eprint = "2001.04495",
    archivePrefix = "arXiv",
    primaryClass = "hep-th",
    reportNumber = "UPR-1302-T, MI-TH-1944",
    doi = "10.1103/PhysRevD.101.066025",
    journal = "Phys. Rev. D",
    volume = "101",
    number = "6",
    pages = "066025",
    year = "2020"
}

@article{Bhattacharjee:2018pqb,
    author = "Bhattacharjee, Srijit and Chakrabarty, Bidisha and Chow, David D. K. and Paul, Partha and Virmani, Amitabh",
    title = {{On late time tails in an extreme Reissner{\textendash}Nordstr{\"o}m black hole: frequency domain analysis}},
    eprint = "1805.10655",
    archivePrefix = "arXiv",
    primaryClass = "gr-qc",
    doi = "10.1088/1361-6382/aade59",
    journal = "Class. Quant. Grav.",
    volume = "35",
    number = "20",
    pages = "205002",
    year = "2018"
}

@article{Angelopoulos:2018uwb,
    author = "Angelopoulos, Yannis and Aretakis, Stefanos and Gajic, Dejan",
    title = {{Late-time asymptotics for the wave equation on extremal Reissner{\textendash}Nordstr{\"o}m backgrounds}},
    eprint = "1807.03802",
    archivePrefix = "arXiv",
    primaryClass = "gr-qc",
    doi = "10.1016/j.aim.2020.107363",
    journal = "Adv. Math.",
    volume = "375",
    pages = "107363",
    year = "2020"
}

@article{Gonzalez-Quesada:2021mmz,
    author = "Gonzalez-Quesada, Kevin and Sabharwal, Subir and Khanna, Gaurav",
    title = "{Scalar and gravitational transient hair for near-extremal black holes}",
    eprint = "2109.02607",
    archivePrefix = "arXiv",
    primaryClass = "gr-qc",
    doi = "10.1103/PhysRevD.105.044032",
    journal = "Phys. Rev. D",
    volume = "105",
    number = "4",
    pages = "044032",
    year = "2022"
}

@article{Burko:2020wzq,
    author = "Burko, Lior M. and Khanna, Gaurav and Sabharwal, Subir",
    title = "{Scalar and gravitational hair for extreme Kerr black holes}",
    eprint = "2005.07294",
    archivePrefix = "arXiv",
    primaryClass = "gr-qc",
    doi = "10.1103/PhysRevD.103.L021502",
    journal = "Phys. Rev. D",
    volume = "103",
    number = "2",
    pages = "L021502",
    year = "2021"
}

@article{Angelopoulos:2018yvt,
    author = "Angelopoulos, Y. and Aretakis, Stefanos and Gajic, Dejan",
    title = "{Horizon hair of extremal black holes and measurements at null infinity}",
    eprint = "1809.10037",
    archivePrefix = "arXiv",
    primaryClass = "gr-qc",
    doi = "10.1103/PhysRevLett.121.131102",
    journal = "Phys. Rev. Lett.",
    volume = "121",
    number = "13",
    pages = "131102",
    year = "2018"
}

@misc{Angelopoulos:2016hln,
	author = "Angelopoulos, Yannis and Aretakis, Stefanos and Gajic, Dejan",
	title = {{Asymptotic blow-up for a class of semilinear wave equations on extremal Reissner-Nordstr{\"o}m spacetimes}},
	eprint = "1612.01562",
	archivePrefix = "arXiv",
	primaryClass = "math.AP",
	month = "12",
	year = "2016"
}

@article{Murata:2013daa,
	author = "Murata, Keiju and Reall, Harvey S. and Tanahashi, Norihiro",
	title = "{What happens at the horizon(s) of an extreme black hole?}",
	eprint = "1307.6800",
	archivePrefix = "arXiv",
	primaryClass = "gr-qc",
	reportNumber = "IPMU13-0144",
	doi = "10.1088/0264-9381/30/23/235007",
	journal = "Class. Quant. Grav.",
	volume = "30",
	pages = "235007",
	year = "2013"
}

@article{PanossoMacedo:2023qzp,
    author = "Panosso Macedo, Rodrigo",
    title = "{Hyperboloidal approach for static spherically symmetric spacetimes: a didactical introduction and applications in black-hole physics}",
    eprint = "2307.15735",
    archivePrefix = "arXiv",
    primaryClass = "gr-qc",
    doi = "10.1098/rsta.2023.0046",
    journal = "Phil. Trans. Roy. Soc. Lond. A",
    volume = "382",
    number = "2267",
    pages = "20230046",
    year = "2024"
}

@article{Zenginoglu:2007jw,
    author = "Zengino{\u{g}}lu, Anil",
    title = "{Hyperboloidal foliations and scri-fixing}",
    eprint = "0712.4333",
    archivePrefix = "arXiv",
    primaryClass = "gr-qc",
    reportNumber = "AEI-2007-177",
    doi = "10.1088/0264-9381/25/14/145002",
    journal = "Class. Quant. Grav.",
    volume = "25",
    pages = "145002",
    year = "2008"
}

@article{Zenginoglu:2008wc,
    author = "Zengino{\u{g}}lu, Anil",
    title = "{A Hyperboloidal study of tail decay rates for scalar and Yang-Mills fields}",
    eprint = "0803.2018",
    archivePrefix = "arXiv",
    primaryClass = "gr-qc",
    reportNumber = "AEI-2008-015",
    doi = "10.1088/0264-9381/25/17/175013",
    journal = "Class. Quant. Grav.",
    volume = "25",
    pages = "175013",
    year = "2008"
}

@article{Zenginoglu:2009ey,
    author = "Zengino{\u{g}}lu, Anil",
    title = "{Asymptotics of black hole perturbations}",
    eprint = "0911.2450",
    archivePrefix = "arXiv",
    primaryClass = "gr-qc",
    doi = "10.1088/0264-9381/27/4/045015",
    journal = "Class. Quant. Grav.",
    volume = "27",
    pages = "045015",
    year = "2010"
}

@article{Couch1984,
  author    = {Couch, W. E. and Torrence, R. J.},
  title     = {Conformal invariance under spatial inversion of extreme {Reissner-Nordstr\"{o}m} black holes},
  journal   = {General Relativity and Gravitation},
  volume    = {16},
  number    = {8},
  pages     = {789--792},
  year      = {1984},
  month     = aug,
  publisher = {Kluwer Academic Publishers-Plenum Publishers},
  doi       = {10.1007/BF00762916},
  url       = {https://link.springer.com/article/10.1007/BF00762916}
}

@article{Agrawal:2025fsv,
    author = "Agrawal, Shreyansh and Charalambous, Panagiotis and Donnay, Laura",
    title = "{Null infinity as an inverted extremal horizon: Matching an infinite set of conserved quantities for gravitational perturbations}",
    eprint = "2506.15526",
    archivePrefix = "arXiv",
    primaryClass = "hep-th",
    doi = "10.21468/SciPostPhys.20.2.054",
    journal = "SciPost Phys.",
    volume = "20",
    number = "2",
    pages = "054",
    year = "2026"
}

@article{Newman:1961qr,
    author = "Newman, Ezra and Penrose, Roger",
    title = "{An Approach to gravitational radiation by a method of spin coefficients}",
    doi = "10.1063/1.1724257",
    journal = "J. Math. Phys.",
    volume = "3",
    pages = "566--578",
    year = "1962"
}

@article{Teukolsky:1972my,
    author = "Teukolsky, S. A.",
    title = "{Rotating black holes - separable wave equations for gravitational and electromagnetic perturbations}",
    reportNumber = "OAP-291",
    doi = "10.1103/PhysRevLett.29.1114",
    journal = "Phys. Rev. Lett.",
    volume = "29",
    pages = "1114--1118",
    year = "1972"
}

@article{Teukolsky:1973ha,
    author = "Teukolsky, Saul A.",
    title = "{Perturbations of a rotating black hole. 1. Fundamental equations for gravitational electromagnetic and neutrino field perturbations}",
    doi = "10.1086/152444",
    journal = "Astrophys. J.",
    volume = "185",
    pages = "635--647",
    year = "1973"
}

@article{Chitre:1976bb,
    author = "Chitre, D. M.",
    title = "{Perturbations of Charged Black Holes}",
    doi = "10.1103/PhysRevD.13.2713",
    journal = "Phys. Rev. D",
    volume = "13",
    pages = "2713--2719",
    year = "1976"
}

@article{Bizon:2012we,
    author = "Bizon, Piotr and Friedrich, Helmut",
    title = {{A remark about wave equations on the extreme Reissner-Nordstr{\"o}m black hole exterior}},
    eprint = "1212.0729",
    archivePrefix = "arXiv",
    primaryClass = "gr-qc",
    doi = "10.1088/0264-9381/30/6/065001",
    journal = "Class. Quant. Grav.",
    volume = "30",
    pages = "065001",
    year = "2013"
}

@article{Lucietti:2012xr,
    author = "Lucietti, James and Murata, Keiju and Reall, Harvey S. and Tanahashi, Norihiro",
    title = {{On the horizon instability of an extreme Reissner-Nordstr{\"o}m black hole}},
    eprint = "1212.2557",
    archivePrefix = "arXiv",
    primaryClass = "gr-qc",
    doi = "10.1007/JHEP03(2013)035",
    journal = "JHEP",
    volume = "03",
    pages = "035",
    year = "2013"
}

@article{Giorgi:2018ldn,
    author = "Giorgi, Elena",
    title = {{Boundedness and Decay for the Teukolsky System of Spin $\pm \,2$ on Reissner{\textendash}Nordstr{\"o}m Spacetime: The Case $|Q| \ll M$}},
    eprint = "1811.03526",
    archivePrefix = "arXiv",
    primaryClass = "gr-qc",
    doi = "10.1007/s00023-020-00923-3",
    journal = "Annales Henri Poincare",
    volume = "21",
    number = "8",
    pages = "2485--2580",
    year = "2020"
}

@article{Giorgi:2020ujd,
    author = "Giorgi, Elena",
    title = "{Electromagnetic-gravitational perturbations of Kerr{\textendash}Newman spacetime: The Teukolsky and Regge{\textendash}Wheeler equations}",
    eprint = "2002.07228",
    archivePrefix = "arXiv",
    primaryClass = "math.AP",
    doi = "10.1142/S0219891622500011",
    journal = "J. Hyperbol. Diff. Equat.",
    volume = "19",
    number = "01",
    pages = "1--139",
    year = "2022"
}

@article{Moreno:2021neu,
    author = "Moreno, Claudia and Degollado, Juan Carlos and N{\'u}{\~n}ez, Dar{\'\i}o and Rodr{\'\i}guez-Leal, Carlos",
    title = "{Gravitational and Electromagnetic Perturbations of a Charged Black Hole in a General Gauge Condition}",
    eprint = "2104.11742",
    archivePrefix = "arXiv",
    primaryClass = "gr-qc",
    doi = "10.3390/particles4020012",
    journal = "Particles",
    volume = "4",
    number = "2",
    pages = "106--128",
    year = "2021"
}

@article{Fornberg:1988,
    author = "Fornberg, Bengt",
    title = "{Generation of finite difference formulas on arbitrarily spaced grids}",
    journal = "Math. Comp.",
    volume = "51",
    number = "184",
    pages = "699--706",
    year = "1988",
    doi = "10.1090/S0025-5718-1988-0935077-0"
}

@article{Vinokur:1983,
    author = "Vinokur, Marcel",
    title = "{On one-dimensional stretching functions for finite-difference calculations}",
    journal = "J. Comput. Phys.",
    volume = "50",
    number = "2",
    pages = "215--234",
    year = "1983",
    doi = "10.1016/0021-9991(83)90065-7"
}

@inproceedings{Hida:2001,
    author = "Hida, Yozo and Li, Xiaoye S. and Bailey, David H.",
    title = "{Algorithms for quad-double precision floating point arithmetic}",
    booktitle = "Proceedings of the 15th IEEE Symposium on Computer Arithmetic",
    publisher = "IEEE Computer Society",
    pages = "155--162",
    year = "2001",
    doi = "10.1109/ARITH.2001.930115"
}

@article{Katagiri:2021xig,
    author = "Katagiri, Takuya and Kimura, Masashi",
    title = "{Aretakis constants and instability in general spherically symmetric extremal black hole spacetimes: Higher multipole modes, late-time tails, and geometrical meanings}",
    eprint = "2112.09832",
    archivePrefix = "arXiv",
    primaryClass = "gr-qc",
    reportNumber = "RUP-21-19",
    doi = "10.1103/PhysRevD.105.064062",
    journal = "Phys. Rev. D",
    volume = "105",
    number = "6",
    pages = "064062",
    year = "2022"
}

@book{Lanczos:1956,
    author = "Lanczos, Cornelius",
    title = "{Applied Analysis}",
    publisher = "Prentice-Hall",
    address = "Englewood Cliffs, NJ",
    year = "1956"
}

@mastersthesis{Dyche:1956,
    author = "Dyche, Chester Wayne",
    title = "{On multiple point Taylor series expansions}",
    school = "Oregon State College",
    year = "1956"
}

@article{Ehle:1973,
    author = "Ehle, Byron L.",
    title = "{{A}-Stable Methods and {Pad\'e} Approximations to the Exponential}",
    journal = "SIAM J. Math. Anal.",
    volume = "4",
    number = "4",
    pages = "671--680",
    year = "1973",
    doi = "10.1137/0504057"
}

@misc{Markakis:2019,
    author = "Markakis, Charalampos M. and O'Boyle, Michael F. and Glennon, Derek and Tran, Khoa and Brubeck, Pablo and Haas, Roland and Schive, Hsi-Yu and Ury{\=u}, K{\=o}ji",
    title = "{Time-symmetry, symplecticity and stability of Euler--Maclaurin and Lanczos--Dyche integration}",
    eprint = "1901.09967",
    archivePrefix = "arXiv",
    primaryClass = "math.NA",
    year = "2019"
}

@misc{OBoyle:2022,
    author = "O'Boyle, Michael F. and Markakis, Charalampos and Gomes Da Silva, Lidia J. and Panosso Macedo, Rodrigo and Valiente Kroon, Juan A.",
    title = "{Conservative Evolution of Black Hole Perturbations with Time-Symmetric Numerical Methods}",
    eprint = "2210.02550",
    archivePrefix = "arXiv",
    primaryClass = "gr-qc",
    year = "2022"
}

@misc{Markakis:2023pfh,
    author = "Markakis, Charalampos and Bray, Sean and Zengino{\u{g}}lu, An{\i}l",
    title = "{Symmetric integration of the 1+1 Teukolsky equation on hyperboloidal foliations of Kerr spacetimes}",
    eprint = "2303.08153",
    archivePrefix = "arXiv",
    primaryClass = "gr-qc",
    month = "3",
    year = "2023"
}

@article{Ansorg:2003,
    author = "Ansorg, M. and Kleinw{\"a}chter, A. and Meinel, R.",
    title = "{Highly accurate calculation of rotating neutron stars: Detailed description of the numerical methods}",
    eprint = "astro-ph/0301173",
    archivePrefix = "arXiv",
    doi = "10.1051/0004-6361:20030618",
    journal = "Astron. Astrophys.",
    volume = "405",
    pages = "711",
    year = "2003"
}

@article{PanossoMacedo:2014,
    author = "Panosso Macedo, Rodrigo and Ansorg, Marcus",
    title = "{Axisymmetric fully spectral code for hyperbolic equations}",
    eprint = "1402.7343",
    archivePrefix = "arXiv",
    primaryClass = "physics.comp-ph",
    doi = "10.1016/j.jcp.2014.07.040",
    journal = "J. Comput. Phys.",
    volume = "276",
    pages = "357--379",
    year = "2014"
}

@article{PanossoMacedo:2022fdi,
    author = "Panosso Macedo, Rodrigo and Leather, Benjamin and Warburton, Niels and Wardell, Barry and Zengino{\u{g}}lu, An{\i}l",
    title = "{Hyperboloidal method for frequency-domain self-force calculations}",
    eprint = "2202.01794",
    archivePrefix = "arXiv",
    primaryClass = "gr-qc",
    doi = "10.1103/PhysRevD.105.104033",
    journal = "Phys. Rev. D",
    volume = "105",
    number = "10",
    pages = "104033",
    year = "2022"
}

@misc{Hintz:2026jiw,
    author = "Hintz, Peter",
    title = "{Perturbations of Kerr-Newman black holes: separation and mode stability}",
    eprint = "2609.33661",
    archivePrefix = "arXiv",
    primaryClass = "gr-qc",
    month = "9",
    year = "2026"
}

@article{Bardeen:1973xb,
    author = "Bardeen, J. M. and Press, W. H.",
    title = "{Radiation fields in the Schwarzschild background}",
    doi = "10.1063/1.1666175",
    journal = "J. Math. Phys.",
    volume = "14",
    pages = "7--19",
    year = "1973"
}

@article{Zenginoglu:2025bridge,
    author = {Zengino{\u{g}}lu, An{\i}l},
    title = "{Bridging time across null horizons}",
    eprint = "2502.08581",
    archivePrefix = "arXiv",
    primaryClass = "gr-qc",
    doi = "10.1007/s10714-025-03410-4",
    journal = "Gen. Rel. Grav.",
    volume = "57",
    number = "4",
    pages = "75",
    year = "2025"
}

@misc{Zenginoglu:2026bwc,
	author = {Zengino{\u{g}}lu, An{\i}l and Bernuzzi, Sebastiano and N{\"u}tzi, Andrea},
	title = "{Semilinear wave equations in homothetic hyperboloidal coordinates and tail decay}",
	eprint = "2608.08863",
	archivePrefix = "arXiv",
	primaryClass = "gr-qc",
	month = "8",
	year = "2026"
}

@article{Richartz:2015saa,
    author = "Richartz, Maur{\'\i}cio",
    title = "{Quasinormal modes of extremal black holes}",
    eprint = "1509.04260",
    archivePrefix = "arXiv",
    primaryClass = "gr-qc",
    doi = "10.1103/PhysRevD.93.064062",
    journal = "Phys. Rev. D",
    volume = "93",
    number = "6",
    pages = "064062",
    year = "2016"
}

\end{document}